\documentclass[11pt,twoside,a4paper]{article}

\usepackage[T1]{fontenc}
\usepackage[utf8]{inputenc}
\usepackage[american]{babel}
\usepackage{amsmath,amssymb,amsthm,mathtools}
\IfFileExists{fourier.sty}{\usepackage{fourier}}{}
\usepackage{enumitem,xcolor}
\usepackage[textwidth=16cm,textheight=21cm,centering]{geometry}
\usepackage[colorlinks=true]{hyperref}
\colorlet{darkblue}{blue!50!black}
\hypersetup{citecolor=darkblue,linkcolor=darkblue,urlcolor=darkblue}
\numberwithin{equation}{section}

\theoremstyle{plain}
\newtheorem{theorem}{Theorem}[section]

\newtheorem{lemma}[theorem]{Lemma}
\newtheorem{corollary}[theorem]{Corollary}
\theoremstyle{definition}
\newtheorem{definition}[theorem]{Definition}
\newtheorem{remark}[theorem]{Remark}
\newtheorem{example}[theorem]{Example}

\newcommand{\Z}{\mathbb Z}
\newcommand{\R}{\mathbb R}
\newcommand{\N}{\mathbb N}
\newcommand{\cB}{\mathcal B}
\newcommand{\cC}{\mathcal C}
\newcommand{\cF}{\mathcal F}
\newcommand{\cH}{\mathcal H}
\newcommand{\fA}{\mathfrak A}
\newcommand{\bY}{\boldsymbol Y}

\newcommand{\e}{\mathrm e}
\newcommand{\ii}{\mathrm i}
\newcommand{\Id}{\mathrm{Id}}
\newcommand{\norm}[1]{\lVert #1\rVert}
\newcommand{\Fnorm}[1]{\norm{#1}_F}
\newcommand{\Bf}{\cB_{\mathrm f}}
\newcommand{\Bs}{\cB_{\mathrm s}}
\newcommand{\Bb}{\cB_{\mathrm b}}
\newcommand{\Bsd}{\cB_{\mathrm{sd}}}
\newcommand{\Bdiam}[1]{\cB^{\oslash #1}}
\newcommand{\SI}{\mathcal S_{\mathrm I}}
\newcommand{\Seq}{\mathcal S_{\mathrm{eq}}}
\newcommand{\Swg}{\mathcal S_{\mathrm{wg}}}

\DeclareMathOperator{\supp}{supp}

\usepackage{etoolbox}

\makeatletter
\patchcmd{\l@section}{1.0em}{0.4em}{}{} 

\newcommand{\@addresses}{}
\newcommand{\address}[1]{\g@addto@macro\@addresses{\par\vskip 0.4em\footnotesize\normalfont\itshape #1}}
\newcommand{\email}[1]{\g@addto@macro\@addresses{\par\vskip 0.2em\footnotesize\normalfont\texttt{#1}}}

\renewcommand{\@maketitle}{%
	\newpage
	\null
	\vskip 1.5em%
	\begin{center}%
		\let\footnote\thanks
		{\normalfont\large\MakeUppercase{\@title}\par} 
		\vskip 1.2em%
		{\normalfont\small\scshape\@author\par} 
		\@addresses
	\end{center}%
	\par
	\vskip 1.5em%
}
\makeatother

\usepackage{csquotes}
\usepackage[backend=biber,style=alphabetic,maxalphanames=4,maxbibnames=99]{biblatex}
\renewbibmacro{in:}{}

\begin{document}
	
	\title{ \vspace{-17mm} \bf   On the Regularity of Transported Interactions \\ 
		in Quantum Lattice Spin Systems}
	\author{  Anna Szczepanek} 
	\address{Institute of Mathematics,    
		Jagiellonian University \\  \L{}ojasiewicza 6, 30-348 Krak\'ow, Poland}

	\maketitle
	
	 	\vspace{-6mm}
	
	\begin{abstract} 
		We study the regularity of transported interactions in translation-invariant quantum spin systems on $\Z^d$. For interactions $\Phi$ and $\Psi$, the local Hamiltonians $\e^{-\ii tH_\Lambda(\Phi)}H_\Lambda(\Psi)\e^{\ii tH_\Lambda(\Phi)}$ determine a canonical transported interaction $\Psi_t$. Using an expansion over chains of overlapping supports, we show that, for short times, $\Psi_t$ retains exponential decay in the cardinality of supports, with a possible loss in the rate, and,  for finite-body interactions,   also the polynomial decay in the diameter of supports and the $F$-norm decay of the inputs. Consequently, under $F$-norm assumptions, the composite dynamics generated by $\Psi_t$ satisfies Lieb--Robinson bounds that vanish at zero evolution time. Moreover, for $\Phi,\Psi\in\cB^r$  we establish the surface-dynamics (SD) property, central to the structural theory of approach to equilibrium of [arXiv:2610.21475]. In the same regime, we prove that equilibrium states are preserved for short times, and at high temperature, so are weak Gibbsianity and specific relative entropy. We also construct a 1-dim example in which
		summability of $\Psi_t$ is lost at a finite time, even though $\Psi \in \cB^r$ and $\Phi$ is a nearest-neighbor interaction. 
	\end{abstract}

	{\small
		\renewcommand{\contentsname}{\large Contents} 
		{\small\setlength{\parskip}{2pt}\tableofcontents}
	}
	
	\section{Introduction}\label{sec:intro}

	\subsection{Transported interaction $\Psi_t$}
	
	This paper builds on \cite{JPT23, JPS26a,JPS26b}; we use the terminology, notation
	and results of these works.   
	We study the regularity of the canonical
	interaction associated with transported Hamiltonians in quantum spin
	systems. Let
	$\Phi$ and $\Psi$ be translation-invariant interactions on $\Z^d$,
	with local Hamiltonians
	$$H_\Lambda(\Phi):=\sum_{X\subseteq\Lambda}\Phi(X),$$
	where $\Lambda$ is a finite subset of $\Z^d$, and local
	dynamics
	$$\tau^t_{\Phi,\Lambda}(A):=\e^{\ii tH_\Lambda(\Phi)}A\,
	\e^{-\ii tH_\Lambda(\Phi)}, \qquad A \in \fA, t \in \R;$$ the setting is recalled in
	Section~\ref{sec:prelim}. For each finite $\Lambda\subseteq\Z^d$
	and $t\in\R$, consider the \emph{transported Hamiltonians}
	\begin{equation}\label{eq:intro-transported}
		H_\Lambda(\Psi|\Phi,t)
		:=\tau^{-t}_{\Phi,\Lambda}\bigl(H_\Lambda(\Psi)\bigr)
		=\e^{-\ii tH_\Lambda(\Phi)}H_\Lambda(\Psi)
		\e^{\ii tH_\Lambda(\Phi)}.
	\end{equation}
	This family is translation covariant and
	$H_\Lambda(\Psi|\Phi,t)\in\fA_\Lambda$. The
	interaction--Hamiltonian correspondence \cite[Eq.~(2.8)]{JPS26a}
	associates with it the interaction
	\begin{equation}\label{eq:mobius}
		\Psi_t(X):=\sum_{Y\subseteq X}(-1)^{|X|-|Y|}H_Y(\Psi|\Phi,t),
		\qquad X\in\cF,
	\end{equation}
	where $\cF$ denotes the collection of all finite subsets of $\Z^d$.
	By M\"obius inversion, $\Psi_t$ is the unique family of operators
	such that
	\begin{equation}\label{eq:Hsum}
		H_\Lambda(\Psi|\Phi,t)
		=\sum_{X\subseteq\Lambda}\Psi_t(X)
		\qquad\text{for every }\Lambda\in\cF,
	\end{equation}
	and it is a translation-invariant interaction. We call $\Psi_t$ the
	\emph{canonical transported interaction}. In particular,
	$\Psi_0=\Psi$ and $H_\Lambda(\Psi_t)=H_\Lambda(\Psi|\Phi,t)$.

	Physically, if the system is prepared in the local Gibbs state of $\Psi$
	in $\Lambda$, with the inverse temperature absorbed into $\Psi$,
	and evolves under $H_\Lambda(\Phi)$ for a time $t$, then it is in
	the local Gibbs state of $\Psi_t$ in $\Lambda$.  Whether this persists in the thermodynamic limit, that is, whether an evolved
	equilibrium state of $\Psi$ is an equilibrium or weak Gibbs state of $\Psi_t$,
	depends on the regularity of $\Psi_t$; see Theorem~\ref{thm:wg}.

	The transported Hamiltonians are studied in \cite{JPS26a} in the
	context of the structural theory of approach to equilibrium. Conservation laws and the propagation of thermodynamic structure are
	established for them in \cite{JPS26b}, mainly by means of Lieb--Robinson
	bounds for the dynamics generated by $\Phi$, while  the foundational question of the  regularity of $\Psi_t$ is left open.  
	Although each finite-volume transformation is unitary,
		$\Psi_t(X)$ may be non-zero for sets $X$ of arbitrarily
		large diameter even if $\Phi$ and $\Psi$ have finite range.
		It is therefore not immediate whether $\Psi_t$ is summable
		or even belongs to the big space of interactions $\Bb$.\footnote{An interaction $\Theta$ belongs to $\Bb$ if
			$\sum_{X\ni0}\norm{\Theta(X)}/|X|<\infty$.}

	Our goal is to investigate under which regularity assumptions on $\Phi$ and $\Psi$, and on which time intervals, $\Psi_t$ belongs to the spaces $\cB^r$ of interactions that decay exponentially   in support cardinality, or to the diameter spaces $\Bdiam{\gamma}$. Either of these conditions implies, for $r>0$ and $\gamma>d$ respectively, that $\Psi_t$ belongs to the space $\Bsd$, see  \eqref{eq:Bsdinclusions} below.\footnote{$\Bsd$ consists of    summable interactions whose derivation, after closure, generates a $C^*$-dynamics. It  is the largest physically natural class of interactions on which the formalism of \cite{JPS26a} is formulated.} The regularity results allow us to identify $\Phi,\Psi\in\cB^r$ as a new regime in which properties central to the structural theory of approach to equilibrium \cite{JPS26a} hold: the surface-dynamics property (SD) and, at high temperature and for short times, the preservation of weak Gibbsianity and the conservation of specific relative entropy. We also investigate whether $\Psi_t$ has finite $F$-norms, which guarantees that Lieb--Robinson bounds hold for the dynamics generated by $\Psi_t$.  In what follows, we first present the regularity results and then discuss the applications.

	\subsection{Results on the regularity of $\Psi_t$}\label{subsec:main}

	Throughout the paper we use the space $\Bs$ of summable interactions and its following subspaces: the spaces
	$\cB^r$ of exponentially decaying interactions, the diameter spaces $\Bdiam{\gamma}$, the space $\Bf$ of
	finite-range interactions, and the spaces  $\cB_F$ of interactions with finite $F$-norm. 
	The notion of $F$-norms is recalled before
	Theorem~\ref{thm:intro-F}. The other spaces are recalled in  Section~\ref{sec:prelim}. All theorems stated in this section are proved in Section~\ref{sec:proofs}.

	We say that an interaction $\Theta$   is \emph{finite-body} if there exists $K\in\N$ such that
	$\Theta(X)=0$ whenever $|X|>K$.
	For such an interaction, let
	\[
	k_\Theta
	:=\max
	\{|X|:\Theta(X)\ne0\}
	\]
	if $\Theta \neq 0$, and $k_\Theta := 1$ otherwise.  
	We denote the space of finite-body interactions  by $\cB^{\#}$.

	We observe that 
	\begin{equation} \label{rem:bounded}
		\norm{\Theta}_{\mathrm s}\le\norm{\Theta}_r
		\le\e^{r(k_\Theta-1)}\norm{\Theta}_{\mathrm s},
		\qquad r\ge0.
	\end{equation}
	Hence, if $\Theta\in\Bs \cap \cB^{\#}$, then $\Theta\in\cB^r$ for every $r>0$. 
	Note also that a finite-range interaction is 
	finite-body, but not conversely. 
	For example, let $S\in\fA_{\{0\}}$ be self-adjoint and non-zero,
	and let $J:\Z^d\to\R$ be even and summable, with $J(x)\ne0$ for
	infinitely many $x$. The pair interaction
	\[
	\Theta(\{x,y\}):=J(x-y)\,\varphi_x(S)\varphi_y(S),\qquad x\ne y,
	\]
	with $\Theta(X):=0$ if $|X|\ne2$, belongs to $\Bs$, has
	$k_\Theta=2$, and has infinite range.

	For an interaction $\Phi\in\Bs \cap \cB^{\#}$, we set\footnote{Replacing each $\Phi(Y)$ by $\Phi(Y)-c_Y\mathbf 1$, where $c_Y\in\R$,
		changes neither $\tau_{\Phi,\Lambda}$ nor $\Psi_t$; choosing for $c_Y$ the midpoint of
		the spectrum of $\Phi(Y)$, which minimizes $\norm{\Phi(Y)-c_Y\mathbf 1}$, can
		only enlarge $T_\Phi$ and $T_\Phi(r',r)$, see \eqref{eq:time2} for the latter quantity.}
	\begin{equation}\label{eq:Tphi}
		T_\Phi:=
		\begin{cases}
			\bigl(2(k_\Phi-1)\norm{\Phi}_{\mathrm s}\bigr)^{-1},
			&k_\Phi\ge2,\\
			\infty,&k_\Phi=1.
		\end{cases}
	\end{equation} 
	\begin{theorem}
		\label{thm:intro-finite}
		Let $\Phi,\Psi\in\Bs \cap \cB^{\#}$ and $|t|<T_\Phi$. Then $\Psi_t\in\cB^r$
		for some $r>0$.
		
		More precisely, if $k_\Phi\ge2$, $r\ge0$ and
		$
		q_r:=2(k_\Phi-1)\norm{\Phi}_r|t|<1,
		$
		then
		$
		\norm{\Psi_t}_r\le\norm{\Psi}_r\,
		(1-q_r)^{-k_\Psi/(k_\Phi-1)-1}.
		$
	\end{theorem}

	Thus, on a time interval depending only
	on $\Phi$, the transported interaction remains summable and  
	retains an exponential decay. Note that for $r=0$ the
	condition $q_0<1$ reads $|t|<T_\Phi$.  
	
	Theorem~\ref{thm:intro-finite} makes no assumption on the diameters of
	the supports of $\Phi$ and $\Psi$, and gives no information on those of $\Psi_t$. 
	The next result shows that under finite-body assumption, polynomial decay in the diameter of
	supports persists on the time interval of Theorem~\ref{thm:intro-finite}.  
	
	\begin{theorem} 
		\label{thm:intro-diameter}
		Let $\Phi,\Psi\in\Bdiam{\gamma}\cap\cB^{\#}$ for some $\gamma>0$, and let $|t|<T_\Phi$. Then
		$\Psi_t\in\Bdiam{\gamma}$. In particular, if $\Phi,\Psi\in\Bf$, then
		$\Psi_t\in\Bdiam{\gamma}$ for every $\gamma>0$. 
	\end{theorem}

	Spatial decay of an interaction can also be measured by $F$-norms, which
	control the total strength of the terms coupling two given sites
	as a function of their distance; they are the natural input of
	the Lieb--Robinson bounds of \cite{NSY19}.
	Following \cite{NSY19}, we define an \emph{$F$-function} as a non-increasing map $F:[0,\infty)\to(0,\infty)$ such that
	\[
	\sum_{x\in\Z^d}F(|x|)<\infty,\qquad C_F:=\sup_{x,y\in\Z^d}\sum_{z\in\Z^d}\frac{F(|x-z|)F(|z-y|)}{F(|x-y|)}<\infty;
	\]
	$C_F$ is the \emph{convolution constant} of $F$.  
	Typical examples of $F$-functions are $F_p(r):=(1+r)^{-p}$ with $p>d$ and $F_{a,p}(r):=\e^{-ar}F_p(r)$ with $a\ge0$; by the triangle inequality, $C_{F_{a,p}}\le C_{F_p}$.
	
	For a given $F$-function, the \emph{$F$-norm} of an interaction $\Theta$ is
	\[
	\Fnorm{\Theta}:=\sup_{x\in\Z^d}\frac{1}{F(|x|)}\sum_{X\supseteq\{0,x\}}\norm{\Theta(X)}.
	\] 
	By translation invariance,
	\begin{equation}\label{eq:twopoint}
		\sum_{X\supseteq\{a,b\}}\norm{\Theta(X)}\le\Fnorm{\Theta}\,F(|a-b|),\qquad a,b\in\Z^d.
	\end{equation}
	Taking $x=0$ in the definition gives $\norm{\Theta}_{\mathrm s}\le F(0)\Fnorm{\Theta}$; hence, $\Fnorm{\Theta}<\infty$ implies that $\Theta \in \Bs$. 
	The next result shows that finite $F$-norms propagate on the time 
	interval $|t|<T_\Phi$ of Theorem~\ref{thm:intro-finite}. 
	
	\begin{theorem} 
		\label{thm:intro-F}
		Let $\Phi,\Psi\in\cB_F \cap \cB^{\#}$.
		Then $\Psi_t\in\cB_F$ if $|t|<T_\Phi$. 
	\end{theorem}

	Note that the  interval $|t| < T_\Phi$, which depends only on $\Phi$, is common to all $F$-functions for which both input
	$F$-norms are finite. 
	In particular, if $\Phi,\Psi\in\Bf$, then
	$\Psi_t\in\cB_F$ for every $F$-function whenever
	$|t|<T_\Phi$, since finite-range interactions have finite $F$-norm for
	every $F$-function.

	Our last regularity result allows inputs with unbounded support cardinalities, provided they decay exponentially. 
	For $0\le r'<r\le\infty$ and an interaction $\Phi$ with
	$\norm{\Phi}_\rho<\infty$ for all $0 \leq \rho<r$, we set 
	\begin{equation}\label{eq:time2}
		T_\Phi(r',r):=\frac 12  \int_{r'}^{r}\frac{1}{\norm{\Phi}_\rho}\mathrm{d} \rho,
	\end{equation} 
	with $T_\Phi(r',r):=\infty$ if $\Phi=0$. Since $\rho\mapsto\norm{\Phi}_\rho$
	is non-decreasing, $T_\Phi(r',r)\ge(r-r')/(2\norm{\Phi}_r)$ for $r<\infty$.
	
	\begin{theorem}
		\label{thm:intro-exponential}
		Let $\Phi,\Psi\in\cB^r$ for some $r>0$, and let $0\le r'<r$. Then
		$\Psi_t\in\cB^{r'}$ whenever $|t|<T_\Phi(r',r)$. In particular,
		$\Psi_t\in\cB^{r'}$ for all sufficiently small $r'>0$ provided that
		$|t|<T_\Phi(0,r)$.
		
		More precisely, if $r'<\mu<r$ and $q:=|t|/T_\Phi(\mu,r)<1$, then
		\[
		\norm{\Psi_t}_{r'}\le\norm{\Psi}_{r'}
		+\frac{q\e^{r-r'-1}}{(1-q)(\mu-r')}\norm{\Psi}_r.
		\] 
	\end{theorem}
	
	When $\Phi,\Psi\in\Bs \cap \cB^{\#}$, both  Theorem~\ref{thm:intro-finite} and Theorem~\ref{thm:intro-exponential}
	apply; we now compare them in this case. Note that if  
	$k_\Phi\ge2$, then $\norm{\Phi}_\rho\le\e^{(\rho-r')(k_\Phi-1)}\norm{\Phi}_{r'}$ for
	$\rho\ge r'$, so that
	$$
	T_\Phi(r',\infty)\ge  (2(k_\Phi-1)\norm{\Phi}_{r'})^{-1},
	$$
	with equality iff all nonzero terms of $\Phi$ have $k_\Phi$ sites; in
	particular, $T_\Phi(0,\infty) \geq T_\Phi$. 
	Consequently,   letting $r\to\infty$ in
	Theorem~\ref{thm:intro-exponential} recovers the time intervals
	of Theorem~\ref{thm:intro-finite} and improves them when
	$\Phi$ has nonzero terms of different cardinalities.
	On the other hand, Theorem~\ref{thm:intro-finite}  bounds $\norm{\Psi_t}_{r'}$ by a
	multiple of $\norm{\Psi}_{r'}$, whereas the bound in
	Theorem~\ref{thm:intro-exponential} involves $\e^{r-r'}\norm{\Psi}_r$ and
	thus degenerates as $r\to\infty$.

		The time restriction in Theorem~\ref{thm:intro-exponential}
		cannot in general be omitted, even for a nearest-neighbor
		interaction $\Phi$ with mutually commuting terms:
		\begin{example}[Loss of summability]\label{ex:loss}
			On the spin-$\tfrac12$ chain there exist a nearest-neighbor
			interaction $\Phi$ with mutually commuting terms and an
			interaction $\Psi$ such that $\Phi,\Psi\in\cB^r$ for every
			$0<r<\log 9$ and  $\Psi_{\pi/2}\in\Bb\setminus\Bs$. 
		\end{example}

	For the interaction $\Phi$  from 
	Example~\ref{ex:loss} we have 
	$\norm{\Phi}_\rho=2\e^\rho$, so that
	\[
	T_\Phi(0,r)=\tfrac 14(1-\e^{-r}).
	\]
	Letting $r\uparrow\log 9$, we see that
	Theorem~\ref{thm:intro-exponential} guarantees
	$\Psi_t\in\cB^{r'}$ for some $r'>0$ whenever
	$|t|<2/9$. In fact, in this example, exponential
	decay persists
	for all $t\in\R\setminus(\frac{\pi}{2}+\pi\Z)$,
	see Remark~\ref{rem:loss}.

	The key to all our regularity results is a componentwise expansion of
	$\Psi_t$ established in Theorem~\ref{thm:chain},  
	\begin{equation} \label{eq:series_intro}
		\Psi_t(X)=\sum_{n\ge0}\frac{(-\ii t)^n}{n!}\, \sum_{\substack{Z\in\cF,\ \bY\in\cC_n(Z)\\ Z\cup\bY=X}}[\Phi(Y_n),[\cdots,[\Phi(Y_1),\Psi(Z)]\cdots]],
	\end{equation}
	where each term $\Psi_t(X)$ is written as a power
	series in $t$ whose coefficients are sums of iterated commutators
	indexed by chains of overlapping supports with union $X$, in the
	spirit of Ruelle's treatment of quantum lattice dynamics
	\cite[Sect.~7.6]{Rue69}.  The   chain formalism of \cite{JPS26b} is recalled in 
	Section~\ref{subsec:chains}. 
	We bound the coefficients of this expansion in norm, without using
	cancellations. For Theorems~\ref{thm:intro-finite},
	\ref{thm:intro-diameter} and~\ref{thm:intro-exponential} we control
	sums over chains whose union contains a given site, through the
	growth of the union along the chain: under the finite-body assumption it grows by at most $k_\Phi-1$ sites per step, which
	yields the time $T_\Phi$; otherwise the growth is absorbed into the
	exponential weight, at the price of a loss in the weight parameter.
	For Theorem~\ref{thm:intro-F} we control sums over chains whose union
	contains two given sites, by induction on the length of the chain.
	
	Closely related commutator estimates appear in the rigorous theory
	of prethermalization \cite{KMS16, ADHH17}.
	In particular,   \cite[Sect.~2.2]{ADHH17} defines 
	commutators of potentials  by grouping terms according to
	the union of their supports. By Theorem~\ref{thm:chain}, for
	conjugation by $\e^{-\ii tH_\Lambda(\Phi)}$ this rule produces exactly
	the canonical interaction $\Psi_t$. For interactions supported on
	connected sets, a direct application of \cite[Lemma~4.1]{ADHH17} gives $\Psi_t\in\cB^{r'}$ on a
	time interval which is shorter by a factor of at least
	$3\e^r/2$ than the interval $|t|<T_\Phi(r',r)$ of Theorem~\ref{thm:intro-exponential}.

	We point out that all time restrictions in Theorems~\ref{thm:intro-finite}--\ref{thm:intro-exponential}
	arise when the terms in \eqref{eq:series_intro} are bounded in norm, without using cancellations, and summed over $X$ with a count of chains that does not use the geometry of $\Z^d$.
	They cannot be removed by simple iteration: although $\Psi_{t+s}=(\Psi_t)_s$, Theorems~\ref{thm:intro-finite}--\ref{thm:intro-F} cannot be applied to $\Psi_t$ since it need not be finite-body. Theorem~\ref{thm:intro-exponential} can be iterated, but applying it first to $\Psi$ and then to $\Psi_t$ gives $\Psi_{t+s}\in\cB^{r''}$ only for $|t+s|<T_\Phi(r',r)+T_\Phi(r'',r')=T_\Phi(r'',r)$, which is the time interval of a single application.
	The restrictions are not always genuine.  
	If the terms of $\Phi$ commute with each other, the iterated commutator in \eqref{eq:series_intro} vanishes unless every $Y_j$ meets $Z$; the sum over the remaining chains grows only exponentially in $n$, and $\Psi_t\in\cB^r$ for all $t\in\R$ and $r\ge0$ whenever $\Phi,\Psi\in\Bs\cap\cB^{\#}$, see Remark~\ref{rem:commuting}.
	For $d=1$ and $\Phi,\Psi\in\Bf$, Araki's count of chains, see \cite[Lemma~4.1 and the proof of Thm~4.2]{Ara69} and \cite[Lemma~4.17(i)]{JPS26b}, shows that already the norm bound on the terms of \eqref{eq:series_intro} gives $\Psi_t\in\cB^r$ for all $r>0$ and all $t\in\R$. 
		In both cases, $\Psi$ is finite-body.
		Example~\ref{ex:loss} shows that exponential decay
		in the cardinality of supports alone does not guarantee
		summability of $\Psi_t$ for all $t\in\R$, even in
		dimension one and for a nearest-neighbor interaction
		$\Phi$ with mutually commuting terms.

	\subsection{Lieb--Robinson bounds}\label{subsec:intro-LR}
	The regularity results above yield Lieb--Robinson bounds for the
	dynamics generated by the canonical transported interaction $\Psi_t$.
	The new input is the control of $\Fnorm{\Psi_t}$ supplied by
	Theorem~\ref{thm:intro-F}.
	
	Let $\Phi,\Psi\in\Bsd$, fix $t\in\R$, and define
	\begin{equation}\label{eq:composite}
		\alpha_t^s
		:=\tau_\Phi^{-t}\circ\tau_\Psi^s\circ\tau_\Phi^t,
		\qquad s\in\R.
	\end{equation}
	Here $t$ is the conjugation time, while $s$ parametrizes the
	composite group. Since
	$$\e^{\ii sH_\Lambda(\Psi|\Phi,t)}
	=\e^{-\ii tH_\Lambda(\Phi)}\e^{\ii sH_\Lambda(\Psi)}
	\e^{\ii tH_\Lambda(\Phi)},$$ we obtain 
	\begin{equation}\label{eq:finitecomposite}
		\alpha_{t,\Lambda}^s
		:=\tau_{\Phi,\Lambda}^{-t}\circ
		\tau_{\Psi,\Lambda}^s\circ
		\tau_{\Phi,\Lambda}^{t}
		=\tau_{\Psi_t,\Lambda}^s,\qquad\Lambda\in\cF.
	\end{equation}
	These finite-volume dynamics
	converge to the composite group:
	\begin{equation}\label{eq:compositelimit}
		\alpha^s_t(A)=\lim_{\{\Lambda\}}\alpha^s_{t,\Lambda}(A),
		\qquad A\in\fA,
	\end{equation}
	locally uniformly in $s$, where $\lim_{\{\Lambda\}}$ denotes the
	limit along cubes centered at the origin. This does not require
	summability of $\Psi_t$. If moreover $\Psi_t\in\Bsd$, then  
	$
	\tau_{\Psi_t}=\alpha_t,
	$
	that is, the composite group is the $C^*$-dynamics generated by
	the closure of the derivation of $\Psi_t$. In particular,
	$\fA_{\mathrm{loc}}$ is then a core for the generator of $\alpha_t$. When $\Fnorm{\Psi_t}<\infty$, the
	Lieb--Robinson theorem \cite{LR72,NSY19} applies directly
	to $\alpha_{t,\Lambda}$ and passes to infinite volume:
	
	\begin{corollary}  
		\label{cor:intro-LR}
		Let $\Phi,\Psi\in\Bsd$, fix $t\in\R$, and suppose that
		$\Fnorm{\Psi_t}<\infty$ for an $F$-function.
		Then
		\[
		\norm{[\alpha_t^s(A),B]}
		\le
		\frac{2\norm{A}\norm{B}}{C_F}
		\bigl(\e^{2C_F\Fnorm{\Psi_t}|s|}-1\bigr)
		\sum_{x\in X,\,y\in Y}F(|x-y|)
		\]
		for every $s\in\R$, all disjoint finite
		$X,Y\subseteq\Z^d$, and all $A\in\fA_X$, $B\in\fA_Y$.
		The same estimate holds with $\alpha_{t,\Lambda}^s$ in place of
		$\alpha_t^s$ for every finite $\Lambda\supseteq X\cup Y$.
		
		In particular, this estimate holds for $|t|<T_\Phi$ if $\,\Phi,\Psi\in\cB_F \cap \cB^{\#}$, and for $|t|<T_\Phi$ and
		every $F$-function if $\,\Phi,\Psi\in\Bf$.
	\end{corollary}
	
	\begin{proof} 
		For finite
		$\Lambda\supseteq X\cup Y$, \cite[Thm~3.1]{NSY19}, applied to the
		time-independent interaction $\Psi_t$, gives the finite-volume estimate
		\[
		\norm{[\tau^s_{\Psi_t,\Lambda}(A),B]}
		\le {2\norm{A}\norm{B}} C_F^{-1}
		\bigl(\e^{2I_{s,0}(\Psi_t)}-1\bigr)D(X,Y),
		\]
		where $I_{s,0}(\Psi_t)= C_F\|\Psi_t\|_F\,|s|$ and $D(X,Y)\le\sum_{x\in X,\,y\in Y}F(|x-y|)$.  
		Since $\alpha_{t,\Lambda}^s=\tau_{\Psi_t,\Lambda}^s$, this is the
		finite-volume claim. Its right-hand side does not depend on $\Lambda$,
		so \eqref{eq:compositelimit} gives the estimate for $\alpha_t^s$.
		
		If $\Phi,\Psi\in\cB_F \cap \cB^{\#}$,
		then $\Phi,\Psi\in\Bs\cap\cB^{\#}\subseteq\cB^r\subseteq\Bsd$ for every $r>0$ by \eqref{eq:Bsdinclusions} and \eqref{rem:bounded}, and Theorem~\ref{thm:intro-F} gives
		$\Fnorm{\Psi_t}<\infty$ for $|t|<T_\Phi$. 
		Finally, if $\Phi,\Psi\in\Bf$, then $\Phi,\Psi\in \cB_F \cap\cB^{\#}$   for every $F$-function.
	\end{proof}

	We stress that the restriction on time in Corollary~\ref{cor:intro-LR}
	concerns only the conjugation parameter $t$; the evolution parameter
	$s$ is arbitrary, and for fixed $t$ the bound is $O(|s|)$ as $s\to0$,
	reflecting the cancellation of the two $\Phi$-evolutions in
	\eqref{eq:composite} at $s=0$.  
	If the three factors in \eqref{eq:composite} are
	treated as successive evolutions, the time-dependent bound
	\cite[Thm~3.1]{NSY19} gives instead the factor
	$\e^{2C_F(2|t|\Fnorm{\Phi}+|s|\Fnorm{\Psi})}-1$, which does not vanish
	at $s=0$.\footnote{Since \cite[Thm~3.1]{NSY19} requires continuity in time, we first reparametrize time by a non-decreasing $C^1$ map whose derivative vanishes at the two switching times; this leaves the evolution and the time integral of the $F$-norm unchanged.}

	\subsection{Consequences for approach to equilibrium}
	\label{subsec:intro-thermo}
	
	In this subsection, the thermodynamic
	notions are those of
	\cite{JPT23, JPS26a, JPS26b}. Recall that 
	$H_\Lambda(\Psi_t)=H_\Lambda(\Psi|\Phi,t)$  for every
	$\Lambda\in\cF$; thus, the surface energies and the local Gibbs states of the
	transported Hamiltonians are those of the interaction $\Psi_t$. 
	We write $\Lambda^c := \Z^d \setminus \Lambda$. As usual, $\SI$ denotes the set of translation-invariant states on $\fA$, and $\Seq(\Psi)\subseteq\SI$ and $\Swg(\Psi)\subseteq\Seq(\Psi)$ the sets of equilibrium and weak  Gibbs states of $\Psi$.  All theorems stated in this section are proved in Section~\ref{sec:proofs2}.

	The surface-dynamics property (SD) of \cite[Def.~4.4]{JPS26a} can be
	stated in terms of $\Psi_t$ as follows: a pair $(\Phi,\Psi)\in\Bsd\times\Bsd$ has
	the (SD) property if the following three conditions hold for all $t$ in a
	neighborhood of $0$:
	\begin{enumerate}[label=\textup{(\roman*)}]\itemsep=-1mm
		\item For every $\Lambda\in\cF$, the surface energy
		\[
		W_\Lambda(\Psi_t):=\lim_{\widetilde\Lambda}
		\sum_{\substack{X\subseteq\widetilde\Lambda\\
				X\cap\Lambda\ne\emptyset \\ X\cap\Lambda^c\ne\emptyset}}\Psi_t(X)
		\]
		exists in norm, where $\widetilde\Lambda$ runs over the finite supersets
		of $\Lambda$, directed by inclusion;
		\item The surface energies vanish in the van Hove sense:
		$
		\lim_{\Lambda}\frac{1}{|\Lambda|}\norm{W_\Lambda(\Psi_t)}=0;
		$
		\item Again in the van Hove sense, 
		$
		\lim_{\Lambda}\frac{1}{|\Lambda|}
		\norm{\tau_\Phi^{-t}\bigl(H_\Lambda(\Psi)\bigr)-H_\Lambda(\Psi_t)}=0.
		$	
	\end{enumerate}
	Conditions (i) and (ii)  hold
	whenever $\Psi_t\in\Bs$, see \cite[Prop.~2.18]{JPS26a}. 
	Condition (iii)
	compares the infinite-volume transport $\tau^{-t}_\Phi(H_\Lambda(\Psi))$
	with the finite-volume one,
	$H_\Lambda(\Psi_t)=\tau^{-t}_{\Phi,\Lambda}(H_\Lambda(\Psi))$. They
	coincide if no term of $\Phi$ intersects both $\Lambda$ and $\Lambda^c$,
	in particular if $k_\Phi=1$.

	\begin{theorem}\label{thm:SD}
		Let $\Phi,\Psi\in\cB^r$ for some $r>0$. Then the pair $(\Phi,\Psi)$ has
		the (SD) property. 
		More precisely, Conditions~(i)--(iii) above hold for $|t|<T_\Phi(0,r)$. 
		
		Consequently, if $\Phi,\Psi\in\Bs \cap \cB^{\#}$, Conditions~(i)--(iii)  hold for
		$|t|<T_\Phi(0,\infty)$, in particular for $|t|<T_\Phi$.
	\end{theorem}

	The (SD) property  is conjectured in \cite{JPS26a} for all pairs in
	$\Bsd\times\Bsd$, and proved in \cite[Thm~3.2]{JPS26b} for
	$\Phi\in\Bdiam{\gamma}$ with $\gamma>2d$ and $\Psi\in{}_1\cB\cap\Bsd$,
	by using Lieb--Robinson bounds for $\tau_\Phi$. 
	Theorem~\ref{thm:SD} complements this result: it requires no decay of $\Phi$ in the
	diameter of supports, thus enlarging the class of pairs known to have the (SD) property.
	For example, consider $\cH=\mathbb C^2$ and the Pauli matrices  $\sigma^{(1)},\sigma^{(2)},
	\sigma^{(3)}$, and let $\Phi_\alpha$   be the long-range
	Heisenberg interaction
	\[
	\Phi_\alpha(\{x,y\}):=J(x-y)\sum_{a=1}^{3}\varphi_x(\sigma^{(a)})\,\varphi_y(\sigma^{(a)}),
	\qquad x\ne y,
	\]
	with $\Phi_\alpha(X):=0$ if $|X|\ne2$ and $J(x):=(1+|x|)^{-\alpha}$, $\alpha>d$.
	Then $\Phi_\alpha\in\cB^r$ for every $r>0$ by \eqref{rem:bounded}, but
	$\Phi_\alpha\in\Bdiam{\gamma}$ only if $\alpha>\gamma+d$. Hence, for any $\Psi\in\cB^r$, $r>0$, Theorem~\ref{thm:SD} gives the (SD) property of $(\Phi_\alpha,\Psi)$ for every
	$\alpha>d$, whereas \cite[Thm~3.2]{JPS26b}
	requires $\alpha>3d$.
	The
	proof of Theorem~\ref{thm:SD} does not use Lieb--Robinson bounds; it
	relies instead on a bound obtained in the proof of
	Theorem~\ref{thm:intro-exponential}.

	By establishing the (SD) property, Theorem~\ref{thm:SD} extends the dynamical
	characterization of constants of motion \cite[Sect.~4]{JPS26a} to the regime $\Phi,\Psi\in\cB^r$.  
	This characterization states that $\Psi$ is
	$\tau_\Phi$-invariant, i.e., its specific energy $E(\Psi)$ is a constant of
	motion of $\tau_\Phi$, if and only if
	$\tau_\Phi^t\circ\tau_\Psi^s=\tau_\Psi^s\circ\tau_\Phi^t$ for all $s,t\in\R$.
	By \cite[Thm~4.5 and Thm~4.8]{JPS26a}, this equivalence holds for every pair
	$(\Phi,\Psi)\in\Bsd\times\Bsd$ with the (SD) property such that $\tau_\Phi$
	preserves the specific entropy: (SD) gives the implication from commutation
	to invariance, and entropy conservation gives the converse. In this way it was
	established in \cite[Thm~3.5]{JPS26b} for $\Phi\in\Bdiam{\gamma}$ with
	$\gamma>2d$ and $\Psi\in{}_1\cB\cap\Bsd$. For $\Phi,\Psi\in\cB^r$,  
	entropy conservation is a classical result of \cite[Thm~5]{LR68} (see also \cite[Thm~2.24]{JPS26a}), while 
	Theorem~\ref{thm:SD} supplies the missing (SD) property.

	Our final result 
	extends to a new regime the results of \cite{JPS26b}
	concerning the preservation of the equilibrium property and of weak
	Gibbsianity, and the conservation law for specific relative entropy.

	\begin{theorem}\label{thm:wg}
		Let $\Phi,\Psi\in\cB^r$ for some $r>0$, and let
		$\omega\in\Seq(\Psi)$. Then
		$
		\omega\circ\tau_\Phi^t\in\Seq(\Psi_t)$ for $|t|<T_\Phi(0,r)$. 
		If, in addition, $\norm{\Psi}_r<r$, then there exists
		$0<t_0\le T_\Phi(0,r)$ such that, for every $|t|<t_0$,
		\begin{enumerate}[label=\textup{(\roman*)}]
			\item
			$\Seq(\Psi_t)=\Swg(\Psi_t)$; in particular,
			$\omega\circ\tau_\Phi^t\in\Swg(\Psi_t)$;
			\item
			for every $\nu\in\SI$, the specific relative entropy
			$s(\nu\circ\tau_\Phi^t\,|\,\omega\circ\tau_\Phi^t)$
			exists and equals $s(\nu\,|\,\omega)$.
		\end{enumerate}
	\end{theorem}

	The first assertion of Theorem~\ref{thm:wg} is the counterpart of the
	preservation of equilibrium states in \cite[Prop.~3.3(i)]{JPS26b},
	proved there for all $t\in\R$ when $\Phi\in\Bdiam{\gamma}$ with
	$\gamma>2d$ and $\Psi\in{}_1\cB\cap\Bsd$.  
	In the high-temperature regime, Parts
	\textup{(i)} and \textup{(ii)} extend from
	$\Phi \in \Bf$ to $\Phi\in\cB^r$ the short-time preservation
	of weak Gibbsianity and conservation of specific relative
	entropy in \cite[Thm~3.6(i) and Thm~3.7(i)]{JPS26b}.

	The remainder of the paper is organized as follows. 
	In Section~\ref{sec:prelim} we recall the setting and discuss the chain representation of $\Psi_t$.  Section~\ref{sec:proofs} provides the proofs of the regularity results  (Theorems~\ref{thm:intro-finite}--\ref{thm:intro-exponential}) and the construction of Example~\ref{ex:loss}, while Section~\ref{sec:proofs2} establishes the consequences for approach to equilibrium (Theorems~\ref{thm:SD}--\ref{thm:wg}).
	
	\medskip

	\textbf{Acknowledgments}. The author  thanks  Vojkan Jak\v{s}i\'c and
	Claude-Alain Pillet for  stimulating discussions and valuable
	insights that contributed to this work. Part of this research
	was carried out during a visit to the Centre de Physique
	Th\'eorique in Marseille. The author is grateful to 
	Alexis Drouot for the invitation and
	to the members of CPT, in particular Annalisa Panati, for their hospitality.

	\section{Preliminaries}\label{sec:prelim}
	
	\subsection{Quantum spin systems and interactions}\label{subsec:interactions}
	
	The lattice $\Z^d$ is equipped with the $\ell_1$ metric, and $\cF$ denotes the collection of finite subsets of $\Z^d$. For $X\in\cF$, we denote by $|X|$   its cardinality and, if $X\neq\emptyset$, by $\oslash(X):=\max_{x,y\in X}|x-y|$   its diameter.
	Let $\cH$ be a finite-dimensional single-site Hilbert space and $\fA_X:=\mathcal B(\bigotimes_{x\in X}\cH)$ for $X\in\cF$. As usual, these algebras are identified under tensoring with identities; $\fA$ denotes their quasi-local inductive limit, $\fA_{\mathrm{loc}}:=\bigcup_{X\in\cF}\fA_X$, and $\supp A$ is the smallest $X$ with $A\in\fA_X$. The translations of $\Z^d$ act on $\fA$ by $*$-automorphisms $\varphi_x$, $x\in\Z^d$.
	
	An interaction is a family $\Theta=\{\Theta(X)\}_{X\in\cF}$ of self-adjoint elements $\Theta(X)\in\fA_X$ with $\Theta(\emptyset)=0$. Throughout the paper all interactions are translation invariant, i.e., $\varphi_x(\Theta(X))=\Theta(X+x)$ for all $X\in\cF$ and $x\in\Z^d$. The range of $\Theta$ is
	$
	R_\Theta:=\sup\{\oslash(X)\mid \Theta(X)\neq0\}\in[0,\infty],
	$
	with $R_\Theta:=0$ if $\Theta=0$, and $\Bf$ denotes the space of
	interactions of finite range. We have $\Bf \subset \cB^{\#}$. 
	
	For a translation-invariant weight $w:\cF\to[0,\infty)$  set $\norm{\Theta}_w:=\sum_{X\ni0}w(X)\norm{\Theta(X)}$.
	We shall use the following norms, cf. \cite{JPS26a},
	\[
	\norm{\Theta}_{\mathrm s}:=\sum_{X\ni0}\norm{\Theta(X)},\qquad
	\norm{\Theta}_{r}:=\sum_{X\ni0}\e^{r(|X|-1)}\norm{\Theta(X)},\qquad
	\norm{\Theta}_{\oslash\gamma}:=\sum_{X\ni0}|X|(1+\oslash(X))^\gamma\norm{\Theta(X)},
	\]
	with $r,\gamma>0$, and denote by $\Bs$, $\cB^r$ and $\Bdiam{\gamma}$ the corresponding Banach spaces. One has $\Bf\subseteq\cB^r\subseteq\Bs$ and $\Bf\subseteq\Bdiam{\gamma}\subseteq\Bs$, while $\cB^r$ and $\Bdiam{\gamma}$ are not comparable \cite[Sect.~2.2]{JPS26a}. Some of the results of \cite{JPS26b} quoted in Section~\ref{sec:intro} are stated for the space ${}_1\cB$ defined by the norm $\sum_{X\ni0}|X|\norm{\Theta(X)}$, which contains $\cB^r$ and $\Bdiam{\gamma}$. For consistency, we also set $\norm{\Theta}_0:=\norm{\Theta}_{\mathrm s}$ and
	$\cB^0:=\Bs$.  
	Recall the inclusions 
	\begin{equation}\label{eq:Bsdinclusions}
		\cB^r\subseteq\Bsd\quad(r>0),\qquad \Bdiam{\gamma}\subseteq\Bsd\quad(\gamma>d),
	\end{equation}
	see \cite[Thm~6.2.4]{BR81} for the first and \cite[Thm~4.8]{BS17} for the second.

	For $\Theta\in\Bs$, the $*$-derivation $\delta_\Theta(A):=\sum_{X\in\cF}\ii[\Theta(X),A]$ on $\fA_{\mathrm{loc}}$ is norm closable\footnote{We will always denote its closure by the same letter.}, and $\Bsd$ is defined as the set of $\Theta\in\Bs$ for which $(\Id\pm\delta_\Theta)\fA_{\mathrm{loc}}$ is dense in $\fA$.  For $\Theta\in\Bsd$ the closure of $\delta_\Theta$ generates a $C^*$-dynamics $\tau_\Theta$ on $\fA$, and
	\begin{equation}\label{eq:dynlimit}
		\tau^u_\Theta(A)=\lim_{\{\Lambda\}}\tau^u_{\Theta,\Lambda}(A)
	\end{equation}
	for all $A\in\fA$, uniformly for $u$ in compact sets, where $\lim_{\{\Lambda\}}$ denotes the limit along cubes centered at the origin \cite[Thm~2.19]{JPS26a}.

	\begin{remark}\label{lem:onsite}
		If $k_\Phi=1$, that is, if $\Phi=0$ or all non-zero terms of $\Phi$
		are one-body, then the terms $\Phi(\{x\})$, $x\in\Z^d$, commute with each other, and $\Phi(\{x\})$
		commutes with $\Psi(X)$ whenever $x\notin X$. Hence
		$\tau^{-t}_{\Phi,\Lambda}(\Psi(X))=\tau^{-t}_{\Phi,X}(\Psi(X))$ for
		$X\subseteq\Lambda$, and the uniqueness in \eqref{eq:Hsum} gives
		$\Psi_t(X)=\tau^{-t}_{\Phi,X}(\Psi(X))$, so
		$$\norm{\Psi_t(X)}=\norm{\Psi(X)},  \qquad X\in\cF, t\in\R.$$
		In consequence, $\Psi_t$ shares the regularity of $\Psi$ for all times, consistently with
		$T_\Phi=\infty$ in \eqref{eq:Tphi}. Thus, in the proofs of regularity
		results we assume $\Phi\ne0$, and $k_\Phi\ge2$ whenever $\Phi \in \cB^{\#}$.
	\end{remark}

	\subsection{Chain formalism}\label{subsec:chains}
	
	We recall the chain formalism of \cite[Sect.~4.6]{JPS26b}.
	
	\begin{definition}\label{def:chains}
		Let $Z\in\cF$ and $n\ge1$. A sequence $\bY=(Y_1,\dots,Y_n)\in\cF^n$ is a \emph{$(Z,n)$-chain} if
		\[
		Y_j\cap\Big(Z\cup\bigcup_{i=1}^{j-1}Y_i\Big)\neq\emptyset,\qquad j=1,\dots,n.
		\]
		Thus each successive set intersects the union of the starting set and the preceding sets; consecutive sets need not intersect. 	The set of $(Z,n)$-chains is denoted $\cC_n(Z)$; for consistency we set   $\cC_0(Z):=\{\emptyset\}$.  
		For $\bY \in \cC_n(Z)$ we   write $Z\cup\bY:=Z\cup\bigcup_{i=1}^nY_i$.  For $\Lambda\in\cF$ we set $\cC^\Lambda_n(Z):=\{\bY\in\cC_n(Z\cap\Lambda)\mid\bigcup_iY_i\subseteq\Lambda\}$.
	\end{definition}
	
	Given an interaction $\Phi$, set $D_\Phi(Y)A:=\ii[\Phi(Y),A]$ for $Y\in\cF$ and $A\in\fA$, and
	\[
	D_\Phi(\bY):=D_\Phi(Y_n)\cdots D_\Phi(Y_1),
	\]
	with the empty product understood to be $\Id$. Thus $D_\Phi(\bY)A=\ii^n[\Phi(Y_n),[\cdots,[\Phi(Y_1),A]\cdots]]$. 
	The expansion \cite[Eq.~(4.29)]{JPS26b} for the restriction of $\Phi$ to $\Lambda \in\cF$ reads 
	\begin{equation}\label{eq:expansion}
		\tau^t_{\Phi,\Lambda}(A)=\sum_{n\ge0}\frac{t^n}{n!}\sum_{\bY\in\cC_n^\Lambda(Z)}D_\Phi(\bY)A, \qquad  A\in\fA_Z, \ Z\in\cF, \ t\in\R.
	\end{equation}
	Since $\Lambda$ is finite, the series converges for all $t$. Note that 
	$D_\Phi(\bY)A\neq0$ implies that  $\bY\in\cC_n(\supp A)$.  
	Moreover, $\supp D_\Phi(\bY)A\subseteq\supp A\cup\bY$, and 
	$\norm{\ii[C,A]}\le2\norm{C}\norm{A}$ gives 
	\begin{equation}\label{eq:Dbound}
		\norm{D_\Phi(\bY)A}\le2^n\norm{A}\prod_{j=1}^n\norm{\Phi(Y_j)}.
	\end{equation}

	The following elementary lemma records how  $Z\cup Y_1\cup\dots\cup Y_j$ grows along a chain.

	\begin{lemma}\label{lem:growth}
		Let $Z\in\cF$ be non-empty, $\bY\in\cC_n(Z)$, and $U_j:=Z\cup Y_1\cup\dots\cup Y_j$. Then, for $0\le j\le n$,
		\begin{enumerate}[label=\textup{(\roman*)}]
			\item $|U_j|\le|Z|+\sum_{i=1}^j(|Y_i|-1)$; in particular, $|U_j|\le|Z|+j(k_\Phi-1)$ if $\Phi\in\cB^{\#}$ and $\Phi(Y_i)\neq0$ for all $i$;
			\item $\oslash(U_j)\le\oslash(Z)+\sum_{i=1}^j\oslash(Y_i)$.
		\end{enumerate}
	\end{lemma}
	
	\begin{proof}
		Let $1\le j\le n$. By the chain property, $Y_j$ contains a point $c\in U_{j-1}$, so $Y_j$ adds at most $|Y_j|-1$ points to $U_{j-1}$, i.e., $|U_j|\le|U_{j-1}|+|Y_j|-1$. The first bound in (i) follows by induction on $j$ since $U_0=Z$, and the second since $|Y_i|\le k_\Phi$ whenever $\Phi(Y_i)\neq0$. 
		
		For (ii), two points of $U_j=U_{j-1}\cup Y_j$ lying both in $U_{j-1}$, or both in $Y_j$, are at distance at most $\oslash(U_{j-1})$, respectively $\oslash(Y_j)$, while for $u\in U_{j-1}$ and $y\in Y_j$,
		\[
		|u-y|\le|u-c|+|c-y|\le\oslash(U_{j-1})+\oslash(Y_j).
		\]
		Hence $\oslash(U_j)\le\oslash(U_{j-1})+\oslash(Y_j)$, which gives (ii) by induction on $j$.
	\end{proof}

	\subsection{Chain representation of $\Psi_t$}\label{sec:chain}
	
	\begin{theorem}\label{thm:chain}
		Let $\Phi$ and $\Psi$ be interactions. For $n\ge0$ and $X\in\cF$ set
		\begin{equation}\label{eq:Psin}
			\Psi^{(n)}(X):=\sum_{\substack{Z\in\cF \\ \bY\in\cC_n(Z)\\ Z\cup\bY=X}}D_\Phi(\bY)\Psi(Z).
		\end{equation}
		\begin{enumerate}[label=\textup{(\roman*)}]
			\item The sum \eqref{eq:Psin} is finite, $\Psi^{(n)}$ is an interaction, and $\Psi^{(0)}=\Psi$.
			\item For every $t\in\R$ and $X\in\cF$ the series below converges absolutely and
			\begin{equation}\label{eq:chainrep}
				\Psi_t(X)=\sum_{n\ge0}\frac{(-t)^n}{n!}\,\Psi^{(n)}(X).
			\end{equation}
		\end{enumerate}
	\end{theorem}
	
	\begin{proof}
		(i) If $(Z,\bY)$ contributes to \eqref{eq:Psin}, then $Z\subseteq X$ and $Y_j\subseteq X$ for all $j$, so the sum has at most $2^{|X|(n+1)}$ terms. Each term $D_\Phi(\bY)\Psi(Z)$ is a self-adjoint element of $\fA_{Z\cup\bY}=\fA_X$, and hence so is $\Psi^{(n)}(X)$. Since translations map $(Z,n)$-chains to $(Z+x,n)$-chains and both
		$\Phi$ and $\Psi$ are translation invariant, so is $\Psi^{(n)}$. If $X=\emptyset$, then $Z=\emptyset$, and since $\cC_n(\emptyset)=\emptyset$ for $n\ge1$, the sum is empty, so $\Psi^{(n)}(\emptyset)=0$.
		Finally, the empty product convention gives
		$\Psi^{(0)}=\Psi$.
		
		(ii) Fix $X$ and put
		$M_{\Phi,X}:=\max_{Y\subseteq X}\norm{\Phi(Y)}$ and
		$M_{\Psi,X}:=\max_{Y\subseteq X}\norm{\Psi(Y)}$.
		By \eqref{eq:Dbound},
		\[
		\norm{\Psi^{(n)}(X)}\le2^{|X|(n+1)}(2M_{\Phi,X})^nM_{\Psi,X},
		\]
		so the series in \eqref{eq:chainrep} converges absolutely for every $t$. Denote its sum by $\Theta_t(X)$ and fix $\Lambda\in\cF$. For $Z\subseteq\Lambda$ one has $\cC^\Lambda_n(Z)=\{\bY\in\cC_n(Z)\mid\bigcup_jY_j\subseteq\Lambda\}$, so that \eqref{eq:expansion}  gives
		\[
		\tau^{-t}_{\Phi,\Lambda}(\Psi(Z))=\sum_{n\ge0}\frac{(-t)^n}{n!}\sum_{\substack{\bY\in\cC_n(Z)\\ Z\cup\bY\subseteq\Lambda}}D_\Phi(\bY)\Psi(Z).
		\] 
		Summing over $Z\subseteq\Lambda$ and grouping the terms according to $X=Z\cup\bY$, we obtain
		\[
		H_\Lambda(\Psi|\Phi,t)=\sum_{Z\subseteq\Lambda}\tau^{-t}_{\Phi,\Lambda}(\Psi(Z))=\sum_{n\ge0}\frac{(-t)^n}{n!}\sum_{X\subseteq\Lambda}\Psi^{(n)}(X)=\sum_{X\subseteq\Lambda}\Theta_t(X).
		\]
		Since $\Lambda$ is arbitrary, the uniqueness of the inclusion--exclusion formula  \eqref{eq:Hsum} yields $\Theta_t=\Psi_t$.
	\end{proof}

	\begin{corollary}\label{cor:majorant}
		Let $\Phi$ and $\Psi$ be as in Theorem~\ref{thm:chain}, and let $t\in\R$. For every translation-invariant weight $w:\cF\to[0,\infty)$,
		\begin{equation}\label{eq:majorant-w}
			\norm{\Psi_t}_w\le\sum_{n\ge0}\frac{|t|^n}{n!}\,\norm{\Psi^{(n)}}_w,
		\end{equation}
		and for all $a,b\in\Z^d$,
		\begin{equation}\label{eq:majorant-ab}
			\sum_{X\supseteq\{a,b\}}\norm{\Psi_t(X)}\le\sum_{n\ge0}\frac{|t|^n}{n!}\sum_{X\supseteq\{a,b\}}\norm{\Psi^{(n)}(X)}.
		\end{equation}
	\end{corollary}
	
	\begin{proof}
		By Theorem~\ref{thm:chain}(ii), $\norm{\Psi_t(X)}\le\sum_{n\ge0}\frac{|t|^n}{n!}\norm{\Psi^{(n)}(X)}$ for every $X\in\cF$. Multiplying by $w(X)$ and summing over $X\ni0$, respectively over $X\supseteq\{a,b\}$, gives the claims. 
	\end{proof}
	
	\section{Proofs of regularity results}\label{sec:proofs}
	\subsection{Proof of Theorem~\ref{thm:intro-finite}}
	\label{sec:support}
	
	We start with an identity that uses only translation invariance.
	
	\begin{lemma}\label{lem:localization}
		Let $n \geq 0$ and	let $G\ge0$ be a function of pairs $(Z,\bY)$ with $\emptyset\ne Z\in\cF$
		and $\bY\in\cC_n(Z)$ such that $G(Z+x,\bY+x)=G(Z,\bY)$ for all
		$x\in\Z^d$, where $\bY+x:=(Y_1+x,\dots,Y_n+x)$. Then
		\begin{equation}\label{eq:orbit}
			\sum_{\substack{(Z,\bY)\\0\in Z\cup\bY}}G(Z,\bY)
			=\sum_{Z\ni0}\sum_{\bY\in\cC_n(Z)}
			\frac{|Z\cup\bY|}{|Z|}\,G(Z,\bY).
		\end{equation}
		
	\end{lemma}

	\begin{proof}
		For $n=0$ the identity is trivial; let $n\ge1$. 	
		All terms below are non-negative, so sums may be rearranged freely. Since $Z\ne\emptyset$, we may write $G(Z,\bY)=\sum_{z\in Z}G(Z,\bY)/|Z|$, and hence
		\[
		\sum_{\substack{(Z,\bY)\\0\in Z\cup\bY}}G(Z,\bY)
		=\sum_{z\in\Z^d}\ \sum_{\substack{(Z,\bY)\\ z\in Z\\ 0\in Z\cup\bY}}\frac{G(Z,\bY)}{|Z|}.
		\]
		Fix $z\in\Z^d$ and translate by $-z$. This maps $\cC_n(Z)$ to $\cC_n(Z-z)$, so $(Z,\bY)\mapsto(Z-z,\bY-z)$ is a bijection from the pairs with $z\in Z$ onto the pairs with $0\in Z$; it preserves $|Z|$ and, by assumption, $G$, and turns the condition $0\in Z\cup\bY$ into $-z\in Z\cup\bY$ for the translated pair. Hence the inner sum equals
		\[
		\sum_{\substack{(Z,\bY)\\ 0\in Z\\ -z\in Z\cup\bY}}\frac{G(Z,\bY)}{|Z|}.
		\]
		Summing over $z\in\Z^d$, each pair $(Z,\bY)$ with $0\in Z$ is counted once for every $z$ such that $-z\in Z\cup\bY$, that is, $|Z\cup\bY|$ times. This gives \eqref{eq:orbit}.
	\end{proof}

	For the remainder of this subsection, $\Phi,\Psi\in\Bs \cap \cB^{\#}$ and $k_\Phi\ge2$ by Remark~\ref{lem:onsite}. By
	\eqref{rem:bounded}, $\Phi, \Psi \in \cB^r$ for every
	$r\ge0$. We put
	$$
	\delta:=k_\Phi-1,\qquad
	\theta:={k_\Psi}/{\delta},\qquad
	c_r:=2\delta\norm{\Phi}_r,
	$$
	so that $c_0=T_\Phi^{-1}$. We use the rising factorial notation
	$(a)_n:=a(a+1)\cdots(a+n-1)$ for
	$n\ge1$, and $(a)_0:=1$.

	\begin{lemma}\label{lem:chainweights}
		For every   $\emptyset\ne Z\in\cF$, $n\ge1$ and $r\ge0$,\footnote{Lemma~\ref{lem:chainweights} with $r=0$, combined with \eqref{eq:Dbound}, corresponds to the multi-commutator bound of \cite[Lemma~3]{KMS16}, which has $k_\Phi$ in place of $\delta=k_\Phi-1$.}
		\[
		\sum_{\bY\in\cC_n(Z)}\prod_{j=1}^n \e^{r(|Y_j|-1)}\norm{\Phi(Y_j)}
		\le \norm{\Phi}_r^n 
		\prod_{j=0}^{n-1}\bigl(|Z|+j\delta\bigr).
		\]
	\end{lemma}
	
	\begin{proof}
		For every finite $U\ne\emptyset$, translation invariance gives
		\[
		\sum_{Y\cap U\ne\emptyset}\e^{r(|Y|-1)}\norm{\Phi(Y)}
		\le\sum_{x\in U}\sum_{Y\ni x}\e^{r(|Y|-1)}\norm{\Phi(Y)}
		=|U|\norm{\Phi}_r.
		\]
		By the chain condition, $Y_j$ meets
		$U_{j-1}:=Z\cup Y_1\cup\cdots\cup Y_{j-1}$, and 
		$|U_{j-1}|\le|Z|+(j-1)\delta$ on a nonzero summand by
		Lemma~\ref{lem:growth}(i). Summing successively over $Y_n,\ldots,Y_1$ and
		applying the bound above with $U=U_{j-1}$ when summing over $Y_j$
		gives the claim.
	\end{proof}

	\begin{proof}[\bf Proof of Theorem~\ref{thm:intro-finite}]
		Let $n\ge1$ and put
		\[
		g(Z,\bY):=2^n\norm{\Psi(Z)}\prod_{j=1}^n\norm{\Phi(Y_j)},\qquad Z\in\cF,\ \bY\in\cC_n(Z),
		\]
		so that, by \eqref{eq:Dbound}   and  \eqref{eq:Psin}, $$\norm{\Psi^{(n)}(X)}\le \sum_{\substack{Z\in\cF \\ \bY\in\cC_n(Z)\\ Z\cup\bY=X}} g(Z,\bY).$$ Hence, for every translation-invariant weight $w$, Lemma~\ref{lem:localization} applied to $G(Z,\bY):=w(Z\cup\bY)g(Z,\bY)$, together with $|Z\cup\bY|\le|Z|+n\delta$ on nonzero summands, see Lemma~\ref{lem:growth}(i), gives
		\begin{equation}\label{eq:master-step}
			\norm{\Psi^{(n)}}_w
			\le\sum_{Z\ni0}\sum_{\bY\in\cC_n(Z)}\frac{|Z|+n\delta}{|Z|}\,w(Z\cup\bY)\,g(Z,\bY).
		\end{equation}
		Moreover, $1\le|Z|\le k_\Psi$ whenever $\Psi(Z)\ne0$, and then
		\begin{equation}\label{eq:rising}
			\frac{|Z|+n\delta}{|Z|}\prod_{j=0}^{n-1}(|Z|+j\delta)=\prod_{j=1}^n(|Z|+j\delta)\le\prod_{j=1}^n(k_\Psi+j\delta)=\delta^n(\theta+1)_n.
		\end{equation}
		
		Now let $r\ge0$ and take $w(X)=\e^{r(|X|-1)}$ in \eqref{eq:master-step}. Along every chain, $|Z\cup\bY|-1\le|Z|-1+\sum_{j=1}^n(|Y_j|-1)$ by Lemma~\ref{lem:growth}(i), so that 
		\[
		w(Z\cup\bY)\,g(Z,\bY)\le\e^{r(|Z|-1)}\norm{\Psi(Z)}\,2^n\prod_{j=1}^n\e^{r(|Y_j|-1)}\norm{\Phi(Y_j)}.
		\]
		Summing over $\bY\in\cC_n(Z)$ by Lemma~\ref{lem:chainweights} and using \eqref{eq:rising}, we obtain
		\begin{equation}\label{eq:master-cardinality}
			\norm{\Psi^{(n)}}_r\le(2\delta\norm{\Phi}_r)^n(\theta+1)_n\sum_{Z\ni0}\e^{r(|Z|-1)}\norm{\Psi(Z)}=\norm{\Psi}_r\,c_r^n(\theta+1)_n,
		\end{equation}
		which also holds for $n=0$. Since $q_r=c_r|t|$, \eqref{eq:majorant-w} gives, for every $r\ge0$ such that $q_r<1$,
		\begin{equation}\label{eq:cardinality-membership}
			\norm{\Psi_t}_r\le\norm{\Psi}_r\sum_{n\ge0}\frac{(\theta+1)_n}{n!}q_r^n=\norm{\Psi}_r(1-q_r)^{-\theta-1},
		\end{equation}
		which is the bound of Theorem~\ref{thm:intro-finite}, since $\theta=k_\Psi/(k_\Phi-1)$.
		
		If $|t|<T_\Phi$, then $q_0=|t|/T_\Phi<1$. Since $q_r\le\e^{r(k_\Phi-1)}q_0$ by \eqref{rem:bounded}, we have $q_r<1$ for all sufficiently small $r>0$, and \eqref{eq:cardinality-membership} gives $\Psi_t\in\cB^r$ for such $r$.
	\end{proof}
	
	\begin{remark}\label{rem:commuting}
		Suppose that the terms of $\Phi$ commute with each other. By the Jacobi identity, the maps $D_\Phi(Y)$, $Y\in\cF$, then commute, so $D_\Phi(\bY)\Psi(Z)=0$ unless $Y_j\cap Z\neq\emptyset$ for all $j$. Restricting \eqref{eq:master-step} to such chains, the sum over $\bY$ factorizes and is bounded by $(|Z|\,\norm{\Phi}_r)^n$ instead of the bound of Lemma~\ref{lem:chainweights}. Hence
		\[
		\norm{\Psi^{(n)}}_r\le(1+n\delta)\bigl(2k_\Psi\norm{\Phi}_r\bigr)^n\norm{\Psi}_r,
		\]
		and \eqref{eq:majorant-w} gives $\norm{\Psi_t}_r\le (1+\delta a )\e^{a}\norm{\Psi}_r$ with $a:=2k_\Psi\norm{\Phi}_r|t|$, for every  $t\in\R$ and $r\ge0$.
	\end{remark}

	\subsection{Proof  of Theorem~\ref{thm:intro-diameter}}
	The proof mimics that of Theorem~\ref{thm:intro-finite}, with the diameter weight in place of the exponential one. We assume $\Phi,\Psi\in\Bdiam{\gamma}\cap\cB^{\#}$ for some $\gamma>0$, and $k_\Phi\ge2$ by Remark~\ref{lem:onsite}.

	Let $n\ge1$ and take $w(X)=|X|(1+\oslash(X))^\gamma$ in \eqref{eq:master-step}, with $g$ as in the proof of Theorem~\ref{thm:intro-finite}. On a nonzero summand, Lemma~\ref{lem:growth} gives
	\[
	|Z\cup\bY|\le|Z|+n\delta \quad\text{and}\quad 1+\oslash(Z\cup\bY)\le(1+\oslash(Z))+\sum_{j=1}^n(1+\oslash(Y_j)).
	\]
	Since $(b_0+\cdots+b_n)^\gamma\le\bigl((n+1)\max_ib_i\bigr)^\gamma\le(n+1)^\gamma\sum_{i=0}^nb_i^\gamma$ for $b_0,\dots,b_n\ge0$, it follows that
	\[
	w(Z\cup\bY)\le(|Z|+n\delta)(n+1)^\gamma\Bigl[(1+\oslash(Z))^\gamma+\sum_{j=1}^n(1+\oslash(Y_j))^\gamma\Bigr].
	\]
	Inserting this bound into \eqref{eq:master-step}, we get
	\[
	\norm{\Psi^{(n)}}_{\oslash\gamma}
	\le2^n(n+1)^\gamma\sum_{Z\ni0}\norm{\Psi(Z)}\,\frac{(|Z|+n\delta)^2}{|Z|}\,Q(Z),
	\]
	where
	\[
	Q(Z):=\sum_{\bY\in\cC_n(Z)}\Bigl[(1+\oslash(Z))^\gamma+\sum_{j=1}^n(1+\oslash(Y_j))^\gamma\Bigr]\prod_{i=1}^n\norm{\Phi(Y_i)}.
	\]
	We bound $Q(Z)$ by summing successively over $Y_n,\ldots,Y_1$, as in the proof of Lemma~\ref{lem:chainweights} with $r=0$: the set $Y_i$ meets $U_{i-1}:=Z\cup Y_1\cup\dots\cup Y_{i-1}$, and $|U_{i-1}|\le|Z|+(i-1)\delta$ on a nonzero summand. In the term containing $(1+\oslash(Z))^\gamma$, each sum over $Y_i$ is bounded by $|U_{i-1}|\norm{\Phi}_{\mathrm s}$, as in that proof. In the term containing $(1+\oslash(Y_j))^\gamma$, the same holds for $i\ne j$, while, by translation invariance,
	\[
	\sum_{Y_j\cap U_{j-1}\ne\emptyset}(1+\oslash(Y_j))^\gamma\norm{\Phi(Y_j)}
	\le|U_{j-1}|\sum_{Y\ni0}(1+\oslash(Y))^\gamma\norm{\Phi(Y)}
	\le|U_{j-1}|\,\norm{\Phi}_{\oslash\gamma}.
	\]
	Hence
	\[
	Q(Z)\le\Bigl[(1+\oslash(Z))^\gamma\norm{\Phi}_{\mathrm s}^n+n\norm{\Phi}_{\mathrm s}^{n-1}\norm{\Phi}_{\oslash\gamma}\Bigr]\prod_{j=0}^{n-1}(|Z|+j\delta).
	\]
	By \eqref{eq:rising} and $|Z|+n\delta\le k_\Psi+n\delta$ on a nonzero summand,
	\[
	\norm{\Psi^{(n)}}_{\oslash\gamma}
	\le(k_\Psi+n\delta)(n+1)^\gamma(2\delta)^n(\theta+1)_n\sum_{Z\ni0}\norm{\Psi(Z)}\Bigl[(1+\oslash(Z))^\gamma\norm{\Phi}_{\mathrm s}^n+n\norm{\Phi}_{\mathrm s}^{n-1}\norm{\Phi}_{\oslash\gamma}\Bigr].
	\]
	Using $\sum_{Z\ni0}(1+\oslash(Z))^\gamma\norm{\Psi(Z)}\le\norm{\Psi}_{\oslash\gamma}$ and $\sum_{Z\ni0} \norm{\Psi(Z)}=\norm{\Psi}_{\mathrm s}$, and factoring out $c_0^n=(2\delta\norm{\Phi}_{\mathrm s})^n$, we obtain 
	\[\norm{\Psi^{(n)}}_{\oslash\gamma}
	\le(k_\Psi+n\delta)(n+1)^\gamma\Bigl[\norm{\Psi}_{\oslash\gamma}
	+n\norm{\Psi}_{\mathrm s} {\norm{\Phi}_{\oslash\gamma}}\norm{\Phi}_{\mathrm s}^{-1}\Bigr]c_0^n(\theta+1)_n,\]
	which also holds for $n=0$. Hence, by \eqref{eq:majorant-w},
	\[
	\norm{\Psi_t}_{\oslash\gamma}
	\le\sum_{n\ge0}(k_\Psi+n\delta)(n+1)^\gamma\Bigl[\norm{\Psi}_{\oslash\gamma}
	+n\norm{\Psi}_{\mathrm s} {\norm{\Phi}_{\oslash\gamma}}\norm{\Phi}_{\mathrm s}^{-1}\Bigr]
	\frac{(\theta+1)_n}{n!}q_0^n.
	\]
	Since the additional factor grows at most polynomially in $n$, the series converges for $q_0=|t|/T_\Phi<1$, as desired.
	
	The case $\Phi,\Psi\in\Bf$ follows since $\Bf\subseteq\Bdiam{\gamma}\cap\cB^{\#}$ for every $\gamma>0$.  
	\hfill \qedsymbol

\subsection{Proof of Theorem~\ref{thm:intro-F}}
\label{sec:Fadapted}

By Remark~\ref{lem:onsite}, we may assume $k_\Phi\ge2$. 
By \eqref{eq:Psin},
\[
\sum_{X\supseteq\{x,y\}}\norm{\Psi^{(n)}(X)}
\le \sum_{\substack{Z\in\cF \\ \bY\in\cC_n(Z)\\
		Z\cup\bY\supseteq\{x,y\}}}
2^n \norm{\Psi(Z)}\prod_{j=1}^n \norm{\Phi(Y_j)} =: S_n(x,y).
\]
We now show that for all $x,y\in\Z^d$ and $n\ge0$,
\begin{equation}\label{eq:Sn}
	\begin{split}
		S_n(x,y) 
		\le\Fnorm{\Psi} c^n(\eta)_n F(|x-y|),
	\end{split}
\end{equation} 
where  
$$c:= T_\Phi^{-1} =2(k_\Phi-1)\norm{\Phi}_{\mathrm s} \quad \text{ and }\quad \eta:=
\frac{k_\Psi\norm{\Phi}_{\mathrm s}
	+(k_\Phi F(0)+2C_F)\Fnorm{\Phi}}
{(k_\Phi-1)\norm{\Phi}_{\mathrm s}}.$$

We proceed by induction on $n$. 
For $n=0$, \eqref{eq:twopoint} gives
$S_0(x,y)\le\Fnorm{\Psi}F(|x-y|)$. 
Let $n\ge1$ and assume that
$S_{n-1}(x,y)\le L\,F(|x-y|)$ for all $x,y\in\Z^d$, where
$L:=\Fnorm{\Psi}c^{n-1}(\eta)_{n-1}$. 

Write a chain of length $n$ as $(\bY,Y_n)$, where
$\bY=(Y_1,\ldots,Y_{n-1})\in\cC_{n-1}(Z)$ and $Y_n$ is the appended set, and put
\[
U:=Z\cup \bY, \qquad 
v(Z, \bY):=2^{n-1}\norm{\Psi(Z)}\prod_{j=1}^{n-1}\norm{\Phi(Y_j)}.
\]
Appending $Y_n$ is allowed exactly when $Y_n\cap U\ne\emptyset$, so
\[
S_{n-1}(x,y)=\sum_{\substack{Z\in\cF\\ \bY\in\cC_{n-1}(Z)\\ U\supseteq\{x,y\}}}\hspace{-2mm} v(Z, \bY),  \qquad  \quad 
S_n(x,y)=\sum_{\substack{Z\in\cF\\ \bY\in\cC_{n-1}(Z)}}\hspace{-2mm} v(Z, \bY)\sum_{\substack{Y_n\cap U\ne\emptyset\\ U\cup Y_n\supseteq\{x,y\}}}\hspace{-2mm}2\norm{\Phi(Y_n)}.
\]

Every summand of $S_n(x,y)$  falls into at least one
of four cases: both sites in $U$, or $x\in U$ and $y\in Y_n$, or $x\in Y_n$ and
$y\in U$, or both sites in $Y_n$. We denote the corresponding
contributions by $I_1,I_2,I_3,I_4$. Then $S_n(x,y)\le I_1+I_2+I_3+I_4$, also when $x=y$. In what follows we bound each contribution in turn.

$\bullet$
\emph{Both sites in $U$.} On every nonzero summand,
$|U|\le k_\Psi+(n-1)\delta$ by Lemma~\ref{lem:growth}(i), where $\delta:=k_\Phi-1$. Thus
\begin{align*}
	\sum_{Y_n\cap U\ne\emptyset}2\norm{\Phi(Y_n)}
	& \le2\norm{\Phi}_{\mathrm s}|U|
	\le2\norm{\Phi}_{\mathrm s}\bigl(k_\Psi+(n-1)\delta\bigr),
\end{align*}
and
\[
I_1\le2\norm{\Phi}_{\mathrm s} \bigl(k_\Psi+(n-1)\delta\bigr) L F(|x-y|).
\]

$\bullet$
\emph{One site in each set.} Let $x\in U$ and $y\in Y_n$. There exists $z\in U \cap Y_n$; summing over all such $z$ can only 
overcount.   
Hence, by the
formula for $S_{n-1}$ above,
\begin{align*}
	I_2
	=\sum_{\substack{Z\in\cF\\ \bY\in\cC_{n-1}(Z)\\ x\in U}}\hspace{-2mm} v(Z, \bY)
	\sum_{\substack{Y_n\cap U\ne\emptyset\\ y\in Y_n}}2\norm{\Phi(Y_n)}
	& 
	\le\sum_{z\in\Z^d}\
	\sum_{\substack{Z\in\cF\\ \bY\in\cC_{n-1}(Z)\\ U\supseteq\{x,z\}}}\hspace{-2mm} v(Z, \bY)
	\sum_{Y_n\supseteq\{z,y\}}2\norm{\Phi(Y_n)} 
	\\ & 
	=\sum_{z\in\Z^d}S_{n-1}(x,z)\sum_{Y_n\supseteq\{z,y\}}2\norm{\Phi(Y_n)}.
\end{align*}
By \eqref{eq:twopoint}  and  
the induction hypothesis,  
\begin{align*}
	I_2 & \le2\Fnorm{\Phi}L\sum_{z\in\Z^d}F(|x-z|)F(|z-y|)
	\\	&
	\le2\Fnorm{\Phi} L\, C_F\, F(|x-y|).
\end{align*}
The same estimate holds for $I_3$ after exchanging $x$ and $y$.

$\bullet$ 
\emph{Both sites in $Y_n$.} 
Swapping the order of summation, we obtain 
\[
I_4=\sum_{Y_n\supseteq\{x,y\}}2\norm{\Phi(Y_n)}
\sum_{\substack{Z\in\cF \\ \bY\in\cC_{n-1}(Z)\\ U\cap Y_n\ne\emptyset}}\hspace{-2mm} v(Z, \bY).  
\]
Fix $Y_n\supseteq\{x,y\}$ with $\Phi(Y_n)\ne0$. 
There exists $z\in U \cap Y_n$; summing over all such $z$ can only 
overcount:   
\[
\sum_{\substack{Z\in\cF \\ \bY\in\cC_{n-1}(Z)\\ U\cap Y_n\ne\emptyset}}\hspace{-2mm} v(Z, \bY)
\le
\sum_{z\in Y_n} \sum_{\substack{Z\in\cF \\ \bY\in\cC_{n-1}(Z)\\ U \ni z  }}\hspace{-2mm} v(Z, \bY) = 
\sum_{z\in Y_n}S_{n-1}(z,z).
\]
By the induction hypothesis with $x=y=z$ we have 
$\sum_{z\in Y_n}S_{n-1}(z,z) \le|Y_n|\,L\,F(0) \leq k_\Phi \,L\,F(0)$. 
In consequence,  by \eqref{eq:twopoint},
\begin{align*}
	I_4  
	& \le
	2 k_\Phi L\,F(0) \sum_{Y_n\supseteq\{x,y\}} \norm{\Phi(Y_n)}  
	\\ & 
	\le 2 k_\Phi   L\,  F(0) \Fnorm{\Phi} F(|x-y|).
\end{align*}

Combining the four bounds, we obtain 
\begin{align*}
	S_n(x,y)
	&\le\bigl[2\norm{\Phi}_{\mathrm s} \bigl(k_\Psi+(n-1)\delta\bigr)
	+2\Fnorm{\Phi} (2C_F + k_\Phi F(0))\bigr]LF(|x-y|)\\
	&=c(\eta+n-1)LF(|x-y|)\\
	&=c^n(\eta)_n\Fnorm{\Psi} F(|x-y|),
\end{align*}
which completes the induction step. Hence, \eqref{eq:Sn} holds.

Therefore, by \eqref{eq:majorant-ab} and \eqref{eq:Sn},  for $|t|<T_\Phi$,  
\begin{align*}
	\sum_{X\supseteq\{x,y\}}\norm{\Psi_t(X)}
	& \le\Fnorm{\Psi}F(|x-y|)
	\sum_{n\ge0}\frac{(\eta)_n}{n!}(c|t|)^n
	=\Fnorm{\Psi}F(|x-y|)(1-|t|/T_\Phi)^{-\eta}.
\end{align*}
The bound is uniform in $x,y$, which gives $\Fnorm{\Psi_t}\le\Fnorm{\Psi}(1-|t|/T_\Phi)^{-\eta}<\infty$, as desired. \hfill\qedsymbol

\subsection{Proof of Theorem~\ref{thm:intro-exponential}}
\label{sec:infrange}

Here we let $\Phi,\Psi\in\cB^r$; unlike in the previous subsections, neither the starting set of
a chain nor the sets appended to it need have bounded cardinality.
In place of Lemma~\ref{lem:chainweights} we will use the following
bound, which is a version of
\cite[Lemma~7.6.1]{Rue69}, see also \cite[Lemma~4.12]{JPS26b}.

\begin{lemma}\label{lem:weightedchain}
	Let $0\ne\Phi\in\cB^r$ and $0\le\mu<r$.
	Then, for every $\emptyset \neq Z\in\cF$ and
	$n\ge1$,
	\[
	\sum_{\bY\in\cC_n(Z)} \e^{\mu|Z\cup\bY|}
	\prod_{j=1}^n\norm{\Phi(Y_j)}
	\le\e^{r|Z|}\,\frac{n!}{(2T_\Phi(\mu,r))^n}.
	\]
\end{lemma}

\begin{proof}
	Let $\emptyset \neq U\in\cF$  and $0\le\nu<\nu'\le r$. By
	translation invariance,
	\begin{align}\nonumber
		\sum_{Y\cap U\ne\emptyset}\e^{\nu|U\cup Y|}\,\norm{\Phi(Y)}
		&\le\e^{\nu|U|}\sum_{x\in U}\sum_{Y\ni x}
		\e^{\nu(|Y|-1)}\,\norm{\Phi(Y)}
		\\    \label{eq:est_r}
		& =|U|\,\e^{\nu|U|}\norm{\Phi}_\nu
		\\& 
		\le\frac{\e^{\nu'|U|}}{\e\,(\nu'-\nu)}\norm{\Phi}_\nu,\nonumber
	\end{align}
	where in the last step we used $s\e^{-cs}\le(\e c)^{-1}$ for
	$s\ge0$ and $c>0$. We put $T:=T_\Phi(\mu,r)$ and choose
	$r=\nu_0>\nu_1>\cdots>\nu_n=\mu$ such that
	$T_\Phi(\nu_j,\nu_{j-1})=T/n$ for $1\le j\le n$; since
	$\rho\mapsto\norm{\Phi}_\rho$ is non-decreasing,
	\[
	\frac{\norm{\Phi}_{\nu_j}}{\nu_{j-1}-\nu_j}\le\frac n{2T}.
	\]
	Let $\bY \in \cC_n(Z)$ and set $U_j:=Z\cup Y_1\cup\cdots\cup Y_j$. The chain-condition on $Y_j$ is $Y_j\cap U_{j-1}\ne\emptyset$. Summing
	successively over $Y_n,Y_{n-1},\ldots,Y_1$, and applying \eqref{eq:est_r} with $U=U_{j-1}$, $\nu=\nu_j$ and
	$\nu'=\nu_{j-1}$ when summing over $Y_j$, we obtain
	\[
	\sum_{\bY\in\cC_n(Z)}  \e^{\mu|U_n|}\prod_{j=1}^n \norm{\Phi(Y_j)}
	\le\e^{r|Z|}\left(\frac{n}{2 T \e }\right)^n.
	\]
	Since $n^n\le\e^nn!$, this proves the claim.
\end{proof}

Since $T_\Phi(\mu,r)\ge(r-\mu)/(2\norm{\Phi}_r)$, the chain
bound of \cite[Lemma~4.12]{JPS26b} for unrestricted chains is contained
in the case $\mu=0$ of Lemma~\ref{lem:weightedchain}.

\begin{proof}[\bf Proof of Theorem~\ref{thm:intro-exponential}]
	Fix
	$0\le r'<r$ and $n\ge1$, and put
	$
	g(Z,\bY):=2^n \norm{\Psi(Z)}\prod_{j=1}^n \norm{\Phi(Y_j)}.
	$
	By   \eqref{eq:Psin},
	\[
	\norm{\Psi^{(n)}(X)}\le\sum_{\substack{Z\in\cF\\ \bY\in\cC_n(Z)\\ Z\cup\bY=X}}g(Z,\bY).
	\] Applying
	Lemma~\ref{lem:localization} to  
	$G(Z, \bY)=\e^{r'(|Z\cup\bY|-1)}g(Z,\bY)$, we get 
	\begin{align}\nonumber
		\norm{\Psi^{(n)}}_{r'}
	&	\le\sum_{X\ni0}\e^{r'(|X|-1)}
		\sum_{\substack{Z\in\cF\\ \bY\in\cC_n(Z)\\ Z\cup\bY=X}}g(Z,\bY)
	  \\&	=\sum_{Z\ni0}\sum_{\bY\in\cC_n(Z)}
		\frac{|Z\cup\bY|}{|Z|}\,\e^{r'(|Z\cup\bY|-1)}g(Z,\bY).\label{eq:weighted-chain-step}
	\end{align}
	
	Let $r'<\mu<r$. Since 
	$s\e^{-(\mu-r')s}\le(\e(\mu-r'))^{-1}$ for $s\ge0$,
	\[
	\frac{|Z\cup\bY|}{|Z|}\,\e^{r'|Z\cup\bY|}
	\le\frac{\e^{\mu|Z\cup\bY|}}{\e(\mu-r')}.
	\]
	Lemma~\ref{lem:weightedchain}  then
	gives
	\begin{align}\nonumber
		\norm{\Psi^{(n)}}_{r'}
		& \le\frac{\e^{-r'}}{\e(\mu-r')}\,\frac{n!}{T_\Phi(\mu,r)^n}
		\sum_{Z\ni0}\e^{r|Z|}\norm{\Psi(Z)}
		 \\ &
		=\frac{\e^{r-r'-1}}{\mu-r'}\norm{\Psi}_r\,\frac{n!}{T_\Phi(\mu,r)^n}. \label{eq:boundM}
	\end{align}
	If $q=|t|/T_\Phi(\mu,r)<1$, then \eqref{eq:majorant-w} gives
	\begin{align*} 
		\norm{\Psi_t}_{r'}
		&\le\norm{\Psi}_{r'}
		+\frac{\e^{r-r'-1}}{\mu-r'}\norm{\Psi}_r
		\sum_{n\ge1}q^n
		=\norm{\Psi}_{r'} 
		+\frac{\e^{r-r'-1}}{\mu-r'}\norm{\Psi}_r\,
		\frac{q}{1-q}.
	\end{align*}
	If $|t|<T_\Phi(r',r)$, then $|t|<T_\Phi(\mu,r)$ for $\mu>r'$ close to
	$r'$; since 
	$\norm{\Psi}_{r'}\le\norm{\Psi}_r<\infty$, we get 
	$\Psi_t\in\cB^{r'}$.

	Finally, $T_\Phi(r',r)\to T_\Phi(0,r)$ as $r'\downarrow0$, so
	$\Psi_t\in\cB^{r'}$ for all sufficiently small $r'>0$ if $|t|<T_\Phi(0,r)$. 
\end{proof}
\subsection{Construction of Example~\ref{ex:loss}}
\label{sec:loss}

Let $X_j$ and $Z_j$ denote the first and third Pauli matrices at site $j$, and
put $X_C:=\prod_{j\in C}X_j$. For $n\ge1$ let
\[
C_n:=\{0,3,\ldots,3(n-1)\},\qquad a_n:=\frac{1}{9^n\,n(n+1)},
\]
and let $\mathcal T$ be the family of all translates of the sets $C_n$,
$n\ge1$. We set
\[
\Phi(\{j,j+1\}):=Z_jZ_{j+1}\quad(j\in\Z),\qquad
\Psi(C):=(-1)^{|C|}a_{|C|}X_C\quad(C\in\mathcal T),
\]
all other terms being zero. Since the origin belongs to exactly two of
the sets $\{j,j+1\}$ and, for each $n\ge1$, to exactly $n$ translates of $C_n$, we have 
\[
\norm{\Phi}_r=2\e^r,\qquad
\norm{\Psi}_r=\sum_{n\ge1}na_n\e^{r(n-1)}<\infty
\quad\text{for }0<r<\log 9 .
\]

We first determine
$\Psi_t$ for arbitrary $t\in\R$. For $C\in\mathcal T$ let
$\mathcal N(C):=(C-1)\cup(C+1)$ be the set of its neighbors. Since the sites of $C$ are
three lattice spacings apart, $|\mathcal N(C)|=2|C|$ and each $y\in \mathcal N(C)$ is adjacent
to exactly one site $x\in C$; put $P_y:=Z_xZ_y$. Let $\Lambda\subset\Z$ be
finite with $C\subseteq\Lambda$.  
The terms of $H_\Lambda(\Phi)$ which anticommute
with $X_C$ are precisely the $P_y$ with
$y\in \mathcal N(C)\cap\Lambda$. For each such $y$,
\[
\e^{-\ii tP_y}X_C\e^{\ii tP_y}
=\e^{-2\ii tP_y}X_C.
\]
All other terms of $H_\Lambda(\Phi)$ commute with $X_C$, and the terms
of $\Phi$ commute with each other. Hence, setting $\mathcal N_\Lambda(C) := \mathcal N(C)\cap\Lambda$, we obtain 
\[
\tau^{-t}_{\Phi,\Lambda}(X_C)
=\left[\prod_{y\in \mathcal N_\Lambda(C)}
\e^{-2\ii tP_y}\right]X_C
=\sum_{D\subseteq \mathcal N_\Lambda(C)}\,
\left[\prod_{y\in D}
\bigl(\e^{-2\ii tP_y}-\mathbf 1\bigr)\right]X_C,
\]
where the last step is obtained by writing each factor as
$\mathbf 1+(\e^{-2\ii tP_y}-\mathbf 1)$ and expanding the product.
Consequently,
\[
H_\Lambda(\Psi|\Phi,t)
=\sum_{\substack{C\in\mathcal T\\ C\subseteq\Lambda}}\,
\sum_{D\subseteq \mathcal N_\Lambda(C)}(-1)^{|C|}a_{|C|}
\left[\prod_{y\in D}
\bigl(\e^{-2\ii tP_y}-\mathbf 1\bigr)\right]X_C.
\]
Collecting the terms with the same $S:=C\cup D$, we obtain
$H_\Lambda(\Psi|\Phi,t)=\sum_{S\subseteq\Lambda}\Psi_t(S)$ with
\begin{equation}\label{eq:loss-Psi}
	\Psi_t(S)=
	\sum_{(C,D)\in\mathcal P(S)}
	(-1)^{|C|}a_{|C|}
	\left[\prod_{y\in D}
	\bigl(\e^{-2\ii tP_y}-\mathbf 1\bigr)\right]X_C,
\end{equation}
where $\mathcal P(S):=\{(C,D):C\in\mathcal T,\ D\subseteq \mathcal N(C),\ C\cup D=S\}$
and $P_y$ is formed with respect to the set $C$ of the summand.  
The right-hand side belongs to $\fA_S$ and is
independent of $\Lambda$. Hence, by uniqueness
in \eqref{eq:Hsum}, it gives the canonical
transported interaction.

Now let $t=\pi/2$. Since 
$\e^{-\ii\pi P_y}=-\mathbf 1$,  each factor in the product equals
$-2\cdot\mathbf 1$. Moreover, $C\cap D=\emptyset$, so that
$(-1)^{|C|}(-2)^{|D|}=(-1)^{|S|}2^{|D|}$, and therefore
\[
\Psi_{\pi/2}(S)=(-1)^{|S|}\sum_{(C,D)\in\mathcal P(S)}a_{|C|}\,2^{|D|}X_C .
\] 
All coefficients in the last sum are positive, and the operators $X_C$
occurring in it have a common eigenvector with eigenvalue $1$, namely the
tensor product over $S$ of eigenvectors of the first Pauli matrix with
eigenvalue $1$. Hence
\[
\norm{\Psi_{\pi/2}(S)}=\sum_{(C,D)\in\mathcal P(S)}a_{|C|}\,2^{|D|}.
\]
Every pair $(C,D)$ occurring in the preceding sum
can be written uniquely as
$(j+C_n,j+E)$, where $n\ge1$, $j\in\Z$ and
$E\subseteq \mathcal N(C_n)$. For fixed $n$ and $E$,
the condition $0\in j+(C_n\cup E)$ is equivalent
to $-j\in C_n\cup E$, so there are exactly
$n+|E|$ admissible values of $j$.
Thus, for $\varepsilon\ge0$, rearranging
nonnegative terms gives
\[
M_\varepsilon
:=\sum_{S\ni0}
\frac{\norm{\Psi_{\pi/2}(S)}}{|S|^\varepsilon}
=\sum_{n\ge1}a_n
\sum_{E\subseteq \mathcal N(C_n)}
(n+|E|)^{1-\varepsilon}2^{|E|}.
\]
Since $\sum_{E\subseteq \mathcal N(C_n)}2^{|E|}=3^{2n}=9^n$, we have
\begin{align*}
	M_1&=\sum_{n\ge1}a_n9^n=\sum_{n\ge1}\frac{1}{n(n+1)}=1,\\
	M_0&\ge\sum_{n\ge1}na_n9^n=\sum_{n\ge1}\frac{1}{n+1}=\infty ,
\end{align*}
that is, $\Psi_{\pi/2}\in\Bb\setminus\Bs$, as desired. In fact, since $n\le n+|E|\le3n$, one also has
\[
M_\varepsilon\le3\sum_{n\ge1}\frac{1}{n^\varepsilon(n+1)}<\infty
\quad\text{for every }\varepsilon>0 .
\]

\begin{remark}\label{rem:loss}
	In Example~\ref{ex:loss}, summability is lost only
	at isolated times. Indeed, if
	$t\in\tfrac{\pi}{2}+\pi\Z$, then
	$\e^{-2\ii tP_y}=-\mathbf 1$ and hence
	$\Psi_t=\Psi_{\pi/2}$.
	
	For arbitrary $t\in\R$, since
	$\norm{\e^{-2\ii tP_y}-\mathbf 1}=2|\sin t|$,
	the triangle inequality gives
	\[
	\norm{\Psi_t(S)}
	\le\sum_{(C,D)\in\mathcal P(S)}
	a_{|C|}(2|\sin t|)^{|D|}.
	\]
	Thus, by the same counting argument as above,
	for $r\ge0$,
	\begin{align*}
		\norm{\Psi_t}_r
		&\le\sum_{n\ge1}
		\sum_{E\subseteq \mathcal N(C_n)} a_n
		(n+|E|)\e^{r(n+|E|-1)}(2|\sin t|)^{|E|}\\[0.33em]
		&\le3\sum_{n\ge1}na_n\e^{r(n-1)}
		(1+2\e^r|\sin t|)^{2n}\\
		&=3\e^{-r}\sum_{n\ge1}\frac{1}{n+1}
		\left(\frac{\e^r(1+2\e^r|\sin t|)^2}{9}\right)^n.
	\end{align*}
	If $|\sin t|<1$, then $(1+2|\sin t|)^2<9$,
	so the last series converges for all sufficiently
	small $r>0$. 
\end{remark}

\begin{remark}
	In Example~\ref{ex:loss}, the conjugation times $t=0$ and $t=\pi/2$ give rise to
	the same composite dynamics.   
	 	Indeed, the formula for
	$\tau^{-\pi/2}_{\Phi,\Lambda}(X_C)$ with $C=\{j\}$ shows that
	$\tau^{-\pi/2}_{\Phi,\Lambda}(X_j)=X_j$ if $j-1,j,j+1\in\Lambda$. 
	Passing to the thermodynamic limit, we obtain
	$\tau_\Phi^{-\pi/2}(X_j)=X_j$. 
	Also, since $Z_j$
	commutes with $H_\Lambda(\Phi)$, we have 
	$\tau_\Phi^{-\pi/2}(Z_j)=Z_j$ for every $j\in\Z$.
	As these operators generate the quasi-local
	algebra, we have  $\tau_\Phi^{-\pi/2}=\Id=\tau_\Phi^{\pi/2}$, and hence, 
	$\alpha_0^s=\alpha_{\pi/2}^s=\tau_\Psi^s$ for $s\in\R$. 	
	Nevertheless, $\Psi_0=\Psi\in\cB^r$ for $0<r<\log 9$, while
	$\Psi_{\pi/2}\in\Bb\setminus\Bs$. Thus the regularity of the canonical
	transported interaction is not determined by the composite dynamics alone.
\end{remark}

\section{Proofs of consequences for approach to equilibrium}\label{sec:proofs2}

\subsection{Proof of Theorem~\ref{thm:SD}}\label{sec:SDproof} 
Given interactions $\Phi$ and $\Psi$, we define for $X\in\cF$ and $n\ge0$
\begin{equation}\label{eq:majorant-M}
	m_n(X):=\sum_{\substack{Z\in\cF \\ \bY\in\cC_n(Z)\\ Z\cup\bY=X}}
	2^n \norm{\Psi(Z)}\prod_{j=1}^n\norm{\Phi(Y_j)},\qquad
	M_t(X):=\sum_{n\ge0}\frac{|t|^n}{n!}\,m_n(X).
\end{equation}
By \eqref{eq:Psin} and \eqref{eq:Dbound}, $\norm{\Psi^{(n)}(X)}\le m_n(X)$.
The proof of Theorem~\ref{thm:intro-exponential} starts from this bound and
from then on estimates only $m_n$, so it also gives the following lemma.

\begin{lemma}\label{lem:M-summable}
	Let $\Phi,\Psi\in\cB^r$ for some $r>0$. Then
	$\sum_{X\ni0}M_t(X)<\infty$ if
	$|t|<T_\Phi(0,r)$.
\end{lemma}

\begin{proof}
	Let $0<\mu<r$. For $n\ge1$, the middle term of \eqref{eq:weighted-chain-step} is
	$\sum_{X\ni0}\e^{r'(|X|-1)}m_n(X)$, and the estimates following
	\eqref{eq:weighted-chain-step} bound this term; hence, by \eqref{eq:boundM} with $r'=0$,
	\[
	\sum_{X\ni0}m_n(X)\le\frac{\e^{r-1}}{\mu}\norm{\Psi}_r\,
	\frac{n!}{T_\Phi(\mu,r)^n}.
	\]
	Since $m_0(X)=\norm{\Psi(X)}$, summing over $n$ gives, for
	$q:=|t|/T_\Phi(\mu,r)<1$,
	\[
	\sum_{X\ni0}M_t(X)\le\norm{\Psi}_{\mathrm s}
	+\frac{\e^{r-1}}{\mu}\norm{\Psi}_r\,\frac{q}{1-q}.
	\]
	Since $T_\Phi(\mu,r)\to T_\Phi(0,r)$ as $\mu\downarrow0$, we may choose
	$\mu$ so small that $q<1$, and the claim follows.
\end{proof}

\begin{proof}[\bf Proof of Theorem~\ref{thm:SD}]
	Let $|t|<T_\Phi(0,r)$. Recall that $\Phi,\Psi\in\Bsd$ by \eqref{eq:Bsdinclusions}. By Theorem~\ref{thm:intro-exponential}, $\Psi_t\in\Bs$, so
	Conditions~(i) and~(ii) hold.
	
	For Condition~(iii), let $Z\in\cF$. For every $\Lambda\in\cF$
	with $Z\subseteq\Lambda$, \eqref{eq:expansion} gives
	\begin{equation}\label{eq:SD-finite}
		\tau^{-t}_{\Phi,\Lambda}(\Psi(Z))
		=\sum_{n\ge0}\frac{(-t)^n}{n!}
		\sum_{\substack{\bY\in\cC_n(Z)\\ Z\cup\bY\subseteq\Lambda}}
		D_\Phi(\bY)\Psi(Z).
	\end{equation}
	We claim that the infinite-volume counterpart
	\begin{equation}\label{eq:SD-infinite}
		\tau^{-t}_{\Phi}(\Psi(Z))
		=\sum_{n\ge0}\frac{(-t)^n}{n!}
		\sum_{\bY\in\cC_n(Z)}
		D_\Phi(\bY)\Psi(Z)
	\end{equation}
	holds, with an absolutely convergent series. Granting this, subtracting
	\eqref{eq:SD-finite} from \eqref{eq:SD-infinite} and summing over
	$ Z\subseteq\Lambda$, we obtain
	\begin{equation}\label{eq:SD-difference}
		\tau^{-t}_\Phi(H_\Lambda(\Psi))-\tau^{-t}_{\Phi,\Lambda}(H_\Lambda(\Psi))
		=\sum_{n\ge0}\frac{(-t)^n}{n!}
		\sum_{ Z\subseteq\Lambda }
		\sum_{\substack{\bY\in\cC_n(Z)\\ Z\cup\bY\not\subseteq\Lambda}}
		D_\Phi(\bY)\Psi(Z).
	\end{equation}
	
	To prove the infinite-volume claim, we apply the majorants \eqref{eq:majorant-M}. Assume $Z\ne\emptyset$ and let $z\in Z$. By \eqref{eq:Dbound} and the translation invariance of $M_t$,
	\[
	\sum_{n\ge0}\frac{|t|^n}{n!}\sum_{\bY\in\cC_n(Z)}
	\norm{D_\Phi(\bY)\Psi(Z)}
	\le\sum_{X\supseteq Z}M_t(X)\le\sum_{X\ni z}M_t(X)=\sum_{X\ni0}M_t(X),
	\]
	which is finite by Lemma~\ref{lem:M-summable}. Hence, the series in
	\eqref{eq:SD-infinite} converges absolutely. Let $\Lambda$ run through the
	centered cubes in \eqref{eq:SD-finite}. The left-hand side converges to
	$\tau^{-t}_\Phi(\Psi(Z))$ by \eqref{eq:dynlimit}, and the right-hand side
	converges to that of \eqref{eq:SD-infinite} by the dominated convergence
	theorem. This proves the claim.
	
	To estimate \eqref{eq:SD-difference}, we group its terms according to
	$U=Z\cup\bY$, which meets $\Lambda$ and is not contained in $\Lambda$.
	By \eqref{eq:Dbound},
	\[
	\norm{\tau^{-t}_\Phi(H_\Lambda(\Psi))- \tau^{-t}_{\Phi,\Lambda}(H_\Lambda(\Psi))}
	\le \sum_{n\ge0}\frac{|t|^n}{n!}
	\sum_{\substack{U\cap\Lambda\ne\emptyset\\ U\cap\Lambda^c\ne\emptyset}} m_n(U)
	=\sum_{\substack{U\cap\Lambda\ne\emptyset\\ U\cap\Lambda^c\ne\emptyset}} M_t(U).
	\]
	We set $\Theta_t(X):=M_t(X)\mathbf 1$ and note that the
	right-hand side above coincides with $\norm{W_\Lambda(\Theta_t)}$. Since
	$\Theta_t\in\Bs$ by Lemma~\ref{lem:M-summable}, we have
	$\lim_{\Lambda}\frac{1}{|\Lambda|}\norm{W_\Lambda(\Theta_t)}=0$, see
	\cite[Prop.~2.18(ii)]{JPS26a}; thus, Condition~(iii) follows.
	
	Finally, if $\Phi,\Psi\in\Bs \cap \cB^{\#}$, then $\Phi,\Psi\in\cB^r$ for every $r>0$, and $T_\Phi(0,r)\uparrow T_\Phi(0,\infty)$ as
	$r\to\infty$. Hence the conditions hold for $|t|<T_\Phi(0,\infty)$, and
	$T_\Phi(0,\infty)\ge T_\Phi$ by the discussion following
	Theorem~\ref{thm:intro-exponential}.
\end{proof}

\subsection{Proof of Theorem~\ref{thm:wg}}\label{sec:WGproof}

Recall that $\Phi,\Psi\in\Bsd$ by \eqref{eq:Bsdinclusions}, and that if $\Theta\in\Bsd$, then $\Seq(\Theta)$ coincides with the set of translation-invariant $(\tau_\Theta,1)$-KMS states, see \cite[Thm~2.20]{JPS26a}. Thus, $\omega$ is $(\tau_\Psi,1)$-KMS, and $\omega_t:=\omega\circ\tau_\Phi^t$ is a translation-invariant $(\alpha_t,1)$-KMS state for every $t\in\R$. 
Fix $|t|<T_\Phi(0,r)$. By Theorem~\ref{thm:intro-exponential} and \eqref{eq:Bsdinclusions}, $\Psi_t\in\cB^{\tilde r}\subseteq\Bsd$ for some $\tilde r>0$, hence $\alpha_t=\tau_{\Psi_t}$. This gives $\omega_t\in\Seq(\Psi_t)$, which proves the first claim.

Now assume that $\norm{\Psi}_r<r$, and fix $r'$ and $\mu$ with
$\norm{\Psi}_r<r'<\mu<r$. Since $\norm{\Psi}_{r'}\le\norm{\Psi}_r<r'$,
we have $\varepsilon:=r'-\norm{\Psi}_{r'}>0$. Put
\[
C:=\frac{\e^{r-r'-1}}{\mu-r'}\norm{\Psi}_r,\qquad
t_0:=\frac{\varepsilon}{\varepsilon+C}\,T_\Phi(\mu,r)<T_\Phi(0,r).
\]
If $|t|<t_0$, then $q:=|t|/T_\Phi(\mu,r)<\varepsilon/(\varepsilon+C)\le1$, so
$Cq/(1-q)<\varepsilon$, and Theorem~\ref{thm:intro-exponential} gives
\[
\norm{\Psi_t}_{r'}\le\norm{\Psi}_{r'}+C\,\frac{q}{1-q}
<\norm{\Psi}_{r'}+\varepsilon=r'.
\]
For such $t$, \cite[Thm~2.11]{JPT23} gives
$\Seq(\Psi_t)=\Swg(\Psi_t)$, in particular $\omega_t\in\Swg(\Psi_t)$, which proves \textup{(i)}.

For \textup{(ii)}, let $|t|<t_0$ and $\nu\in\SI$, and put $\nu_t:=\nu\circ\tau_\Phi^t\in\SI$. We note that $\omega\in\Swg(\Psi)$ by \cite[Thm~2.11]{JPT23} applied to $\Psi$; hence, \cite[Prop.~2.15]{JPS26a} guarantees that   $s(\nu\,|\,\omega)$ exists and 
\begin{equation*}
	s(\nu\,|\,\omega) = -s(\nu)+\nu(E(\Psi))+P(\Psi).
\end{equation*}
Since $\Phi\in\cB^r$, $s(\nu_t)=s(\nu)$ by \cite[Thm~5]{LR68}; see also \cite[Thm~2.24]{JPS26a}. Moreover, $P(\Psi_t)=P(\Psi)$ since $H_\Lambda(\Psi_t)$ is unitarily equivalent to $H_\Lambda(\Psi)$. By Theorem~\ref{thm:SD},
\[
\bigl|\nu_t(H_\Lambda(\Psi_t))-\nu(H_\Lambda(\Psi))\bigr|
\le\norm{H_\Lambda(\Psi|\Phi,t)-\tau_\Phi^{-t}(H_\Lambda(\Psi))}
=o(|\Lambda|),
\]
which gives $\nu_t(E(\Psi_t))=\nu(E(\Psi))$. Consequently,
\begin{align}\label{eq:wg-key2}
	-s(\nu_t)+\nu_t(E(\Psi_t))+P(\Psi_t)
	& =-s(\nu)+\nu(E(\Psi))+P(\Psi)
	=  s(\nu\,|\,\omega). 
\end{align}
Since   $\omega_t\in\Swg(\Psi_t)$ by   \textup{(i)}, using again \cite[Prop.~2.15]{JPS26a} we conclude that   $s(\nu_t\,|\,\omega_t)$ exists and is equal to the left-hand side of \eqref{eq:wg-key2}. This proves \textup{(ii)}. \hfill \qedsymbol

\printbibliography[heading=bibintoc]

\end{document}